\documentclass{article}

\usepackage{microtype}
\usepackage{graphicx}
\usepackage{subcaption}
\usepackage{booktabs} 
\usepackage{multirow}
\usepackage{tabularx}

\usepackage{hyperref}

\usepackage[preprint]{icml2027}
\makeatletter
\renewcommand{\Notice@String}{}
\makeatother

\usepackage{amsmath}
\usepackage{amssymb}
\usepackage{mathtools}
\usepackage{amsthm}

\usepackage[capitalize,noabbrev]{cleveref}

\theoremstyle{plain}

\theoremstyle{definition}

\theoremstyle{remark}

\icmltitlerunning{Beyond Missing Content: Content-Context Co-Reconstruction for Incomplete Multimodal Sentiment Analysis}

\makeatletter
\patchcmd{\printAffiliationsAndNotice}
  {{\bf AUTHORERR: Missing \textbackslash{}icmlcorrespondingauthor.}}
  {}
  {}
  {\PackageWarning{icml}{Correspondence patch failed}}
\makeatother

\begin{document}

\twocolumn[
  \icmltitle{Beyond Missing Content: Content-Context Co-Reconstruction for Incomplete Multimodal Sentiment Analysis}


\makeatletter

\begin{icmlauthorlist}
    \icmlauthor{Yan Zhuang}{uestc,polyu}
    \icmlauthor{Minhao Liu}{uestc}
    \icmlauthor{Yanru Zhang}{uestc}
    \icmlauthor{Li Ma}{uestc}
    \icmlauthor{Weilong Chen}{uestc}
    \icmlauthor{Xingyu Wu}{polyu}
    \icmlauthor{Jiawen Deng}{uestc}
    \icmlauthor{Fuji Ren}{uestc}
\end{icmlauthorlist}

\icmlaffiliation{uestc}{
    University of Electronic Science and Technology of China,
    Chengdu, China
}

\icmlaffiliation{polyu}{
    The Hong Kong Polytechnic University,
    Hong Kong SAR, China
}

\icmlkeywords{
    Incomplete Multimodal Sentiment Analysis,
    Multimodal Learning,
    Content-Context Co-Reconstruction
}

  \vskip 0.3in
]


\printAffiliationsAndNotice{}  

\begin{abstract}
Incomplete multimodal sentiment analysis focuses on learning effective sentiment representations from partially observed multimodal inputs. Existing reconstruction-based methods primarily exploit available observations to recover missing content. However, the impact of partial information loss within modalities can extend beyond missing positions, degrading the contextual representations used for content recovery. In this paper, we propose \textbf{C3R}, a \textbf{C}ontent-\textbf{C}ontext \textbf{C}o-\textbf{R}econstruction framework that jointly reconstructs missing content and degraded context by exploiting their inherent interdependence and cross-modal complementarity. Specifically, C3R introduces a content--context co-reconstruction mechanism that models content-induced contextual changes and leverages reconstructed context to enhance content recovery. A multimodal co-reconstruction mechanism further incorporates complementary observed and reconstructed information across modalities to enhance both reconstruction targets. Extensive experiments on four datasets demonstrate the effectiveness of C3R across varying missing rates, achieving average F1 improvements of 2.90 and 2.08 percentage points on CMU-MOSI and CH-SIMS, respectively.
\end{abstract}

\section{Introduction}
\label{sec:introduction}

Multimodal sentiment analysis (MSA) aims to understand human sentiment by integrating information from linguistic, acoustic, and visual modalities \citep{zadeh2016mosi,zadeh2018multimodal,liang2024foundations}. To capture the complementary sentiment cues across modalities, existing studies have developed various multimodal interaction and fusion mechanisms \citep{zhuang2024glomo} for learning informative sentiment representations \citep{zhang2023almt,he2026ebmc}. However, in practical scenarios, signal interruptions, sensor failures, and environmental interference can result in partial information loss within individual modalities, making complete multimodal inputs difficult to acquire. Incomplete multimodal sentiment analysis therefore focuses on learning effective sentiment representations from partially observed multimodal inputs \citep{zhang2024lnln,li2024hrlf,zhu2025prmf,zou2026dear}.

Existing methods address partial information loss through missing-content recovery and robust representation learning. For example, TFR-Net \citep{yuan2021transformer} employs Transformer-based feature reconstruction, while API \citep{wang2026api} exploits instance-adaptive semantic prototypes to guide missing-information imputation. Beyond recovering missing information, DEAR \citep{zou2026dear} considers the distributional consistency and reliability of reconstructed representations for sentiment prediction. Other studies enhance representation robustness through uncertainty-aware proxy representations in P-RMF \citep{zhu2025prmf} and LLM-derived latent semantics in SemMSA \citep{li2026semmsa}. Despite these advances, the implications of partial information loss for the representations of available observations and their role in reconstruction remain underexplored.

\begin{figure}[t]
    \centering
    \includegraphics[width=\linewidth]{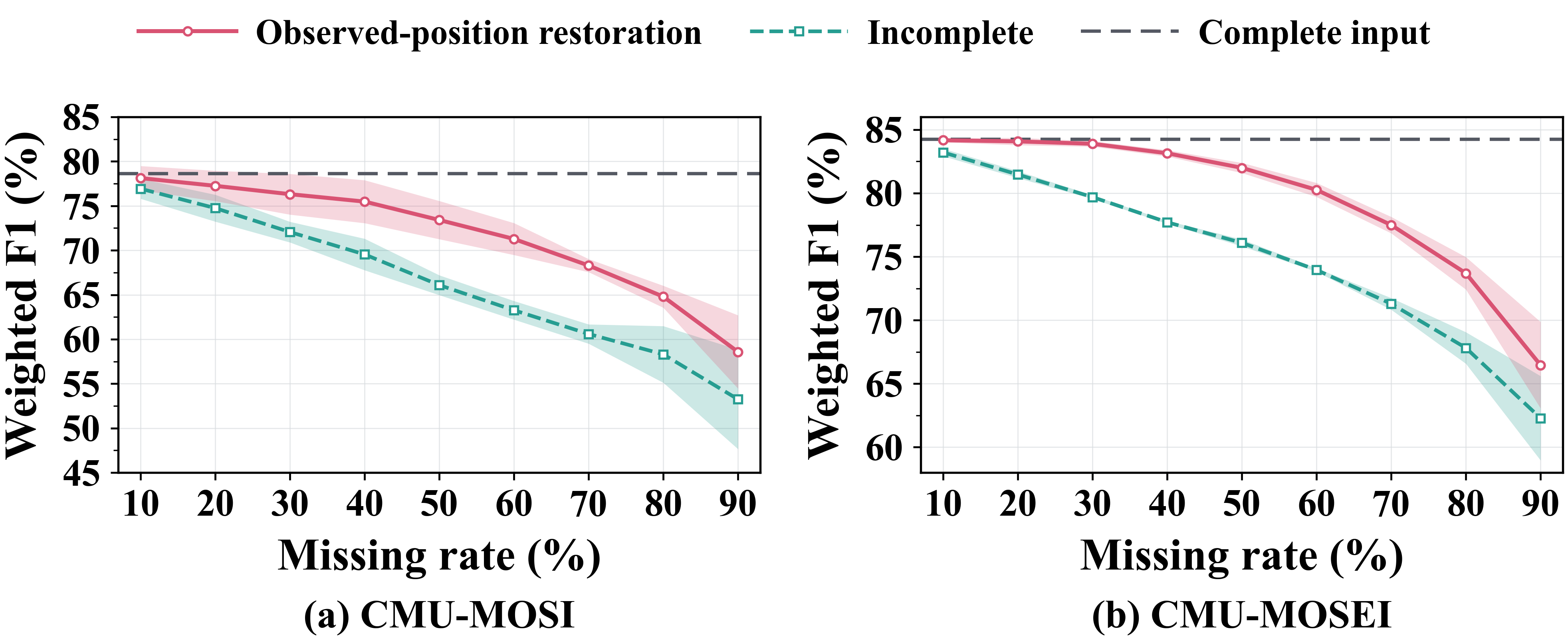}
    \caption{Effect of restoring contextual representations at observed positions on weighted F1, with missing-position representations and the predictor fixed. Shaded regions indicate standard deviation across three random runs.}
    \label{fig:motivation}
\end{figure}

The representations of available observations depend not only on their local content but also on contextual interactions with surrounding information \citep{c3r_vaswani2017attention,c3r_devlin2019bert}. Consequently, partial information loss can alter contextual representations even at positions where the original information remains available. For example, masking ``not'' in ``not particularly good'' can change the contextual representation of ``good'' and its contribution to sentiment prediction. To examine the predictive impact of such changes, we replace the representations at observed positions of incomplete inputs with their complete-input counterparts, while keeping the missing-position representations and the predictor unchanged. As shown in Figure~\ref{fig:motivation}, this replacement improves the mean weighted F1 at all nine missing rates on both CMU-MOSI and CMU-MOSEI. These results indicate that contextual representations at observed positions provide additional opportunities for reconstruction under partial information loss.

Missing content and degraded context are closely related through contextual interactions. Missing-content recovery relies on contextual representations that can themselves be degraded by information loss, while reconstructed content can enrich contextual interactions and facilitate context recovery. We therefore formulate missing content and degraded context as coupled reconstruction targets whose recovery processes inform each other. In multimodal settings, these interactions can additionally draw on complementary information across modalities, including both available observations and reconstructed representations.

To this end, we propose C3R, a content-context co-reconstruction framework that jointly reconstructs missing content and degraded context by exploiting their interdependence within modalities and complementarity across modalities. Specifically, C3R introduces a content-context co-reconstruction mechanism that models content-induced contextual changes by comparing contextual responses with and without reconstructed content. These changes guide context reconstruction, and the reconstructed context in turn informs content recovery. Building on this intra-modal interaction, a multimodal co-reconstruction mechanism adaptively integrates observed and reconstructed information across modalities for content and context recovery.

Our main contributions are summarized as follows: (i) we empirically reveal the impact of partial information loss on contextual representations at observed positions and formulate missing content and degraded context as coupled reconstruction targets; (ii) we propose C3R, a reconstruction framework that integrates intra-modal dependencies between reconstruction targets with cross-modal complementarity; and (iii) extensive experiments on four datasets validate the effectiveness of C3R and its components.

\section{Related Work}
\label{sec:related}

\subsection{Incomplete Multimodal Representation Learning}

Existing studies on incomplete multimodal representation learning focus on exploiting sentiment cues from partial observations and compensating for unavailable information. HME \citep{zhuang2026hyper} constructs hyper-modality representations to aggregate complementary sentiment cues, while IIE \citep{zhuang2026iie} exploits intra-instance and inter-modal interactions to enhance incomplete representations. HRLF \citep{li2024hrlf} combines representation factorization with hierarchical mutual information maximization to enhance semantic consistency.

When available observations provide insufficient sentiment cues, supplementary representations can compensate for information loss. P-RMF \citep{zhu2025prmf} constructs uncertainty-aware proxy modalities in Gaussian latent spaces and enhances them through dynamic cross-modal information injection. SemMSA \citep{li2026semmsa} derives sentiment-relevant latent semantics from LLMs and aligns them with modality representations through spectral alignment. Explicit representation reconstruction complements these approaches by exploiting dependencies among multimodal observations to estimate missing information.

\begin{figure*}[!t]
\centering
\includegraphics[width=\textwidth]{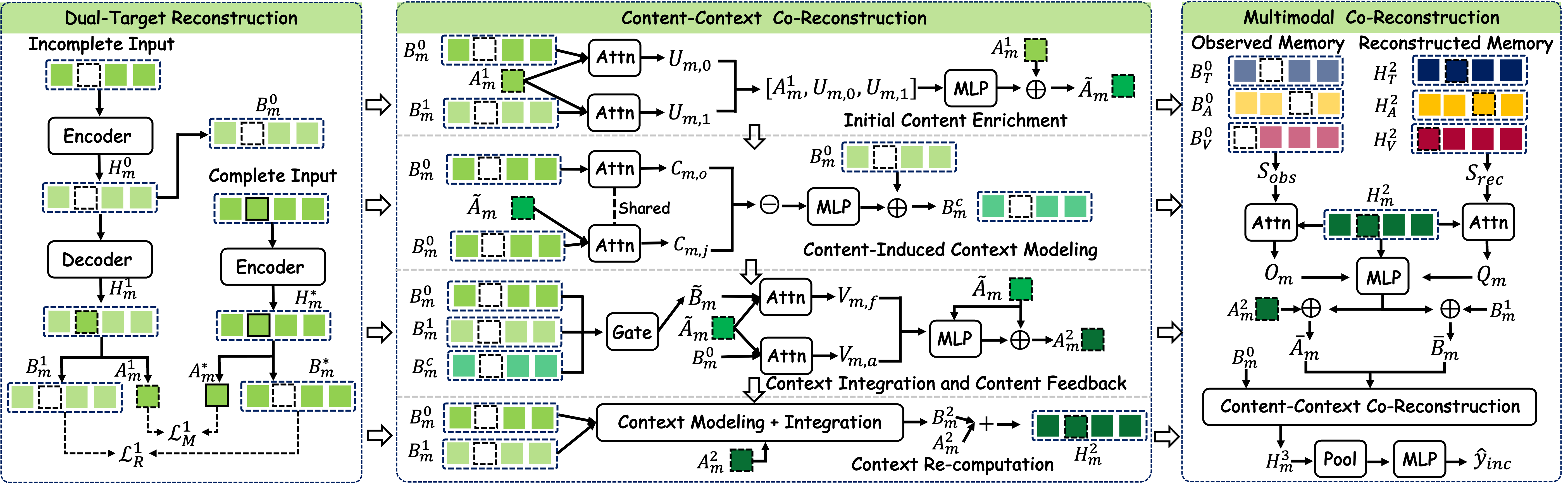}
\caption{Overview of C3R, comprising three modules. Dual-Target Reconstruction generates initial estimates of missing content and degraded context. Content-Context Co-Reconstruction models content-induced contextual changes and leverages reconstructed context to enhance content recovery within each modality. Multimodal Co-Reconstruction further incorporates complementary observed and reconstructed information across modalities to enhance both reconstruction targets.}
\label{fig:framework}
\end{figure*}

\subsection{Reconstruction under Partial Information Loss}
The granularity of information loss influences the cues available for reconstruction. MMIN \citep{zhao2021mmin} reconstructs absent modalities from available streams, whereas within-modality information loss allows reconstruction to additionally exploit intra-modal context. TFR-Net \citep{yuan2021transformer} employs intra-modal and inter-modal attention to extract contextualized features and reconstructs modality sequences under complete-sequence supervision. API \citep{wang2026api} introduces instance-adaptive semantic prototypes to guide missing-information imputation.

The effectiveness of reconstruction also depends on the consistency and reliability of recovered representations. DEAR \citep{zou2026dear} incorporates distributional consistency and representation reliability into reconstruction, while EASE \citep{he-2026-uncertainty} accounts for imputation uncertainty during representation alignment. HyDRA \citep{luo-2026-hydra} adapts the strength of representation correction to the estimated loss of sentiment information.

These studies improve missing-content recovery by enriching reconstruction cues and enhancing representation reliability. However, contextual interactions make observed-position representations dependent on surrounding information. Partial information loss can therefore degrade these contextual representations. Content recovery thus relies on context that may itself require reconstruction, while reconstructed content provides additional information for context recovery. The interdependence between content and context recovery remains less explored. C3R explicitly models their intra-modal interdependence and exploits complementary observed and reconstructed information across modalities for joint recovery.

\section{Methodology}
\label{sec:method}
\subsection{Problem Formulation}
\label{sec:problem}
Let $\mathcal{M}=\{t,a,v\}$ denote the set of textual, acoustic, and visual modalities. For a multimodal sample with sentiment label $y$, let $X_m$ and $\widetilde{X}_m$ denote the complete and partially observed sequences of modality $m\in\mathcal{M}$, respectively. Given sequence length $L_m$, we denote the valid, missing, and observed positions by $P_m$, $M_m\subseteq P_m$, and $R_m=P_m\setminus M_m$, respectively. Incomplete MSA aims to predict $y$ from $\{\widetilde{X}_m\}_{m\in\mathcal{M}}$ under varying degrees of information loss.

\subsection{Framework Overview}
\label{sec:overview}
As illustrated in Figure~\ref{fig:framework}, C3R jointly reconstructs missing content and degraded context for sentiment prediction. Each modality-specific encoder $E_m$ maps $\widetilde{X}_m$ to contextualized representations $H_m^0=E_m(\widetilde{X}_m;P_m)\in\mathbb{R}^{L_m\times d}$, where $d$ is the hidden dimension. During training, the same encoder processes $X_m$ with dropout disabled to obtain reference representations $H_m^\star=E_m(X_m;P_m)$.

We define content and context representations as $A_m^k=[H_m^k]_{M_m}$ and $B_m^k=[H_m^k]_{R_m}$, where $[H]_Z$ retains the rows indexed by $Z$ and zeros out the others. The superscript $k\in\{0,1,2,3,\star\}$ indexes the encoder output, three successive reconstruction outputs, and the complete-input reference, respectively. Accordingly, $A_m^\star$ and $B_m^\star$ constitute the two reconstruction targets. Dual-Target Reconstruction establishes initial estimates of both targets. Content-Context Co-Reconstruction refines these estimates by modeling their interdependence within each modality. Multimodal Co-Reconstruction further enriches the information available for both targets by incorporating complementary observed and reconstructed information across modalities.

\subsection{Dual-Target Reconstruction}
\label{sec:dtr}
To establish initial representations for content-context interactions, we estimate missing content and degraded context using a modality-specific Transformer decoder $G_m$ over the valid sequence. A learnable status embedding $e_m(M_m)\in\mathbb{R}^{L_m\times d}$ encodes the distinction between missing and observed positions in the decoder input:
\begin{equation}
    H_m^1=[G_m(H_m^0+e_m(M_m),H_m^0)]_{P_m},
    \label{eq:dual_reconstruction}
\end{equation}
where the status-aware representations serve as decoder inputs and $H_m^0$ provides the attention memory over valid positions. The decoder output yields the initial content estimate $A_m^1$ and context estimate $B_m^1$. Together with the original context $B_m^0$, these estimates form the inputs to content-context co-reconstruction.

\subsection{Content-Context Co-Reconstruction}
\label{sec:crc}

We omit the modality index $m$ throughout this subsection. Let $\operatorname{Attn}_s(Q,K;I,J)$ denote multi-head attention with queries from positions $I$ of $Q$ and keys and values from positions $J$ of $K$, where $s$ indexes the attention parameters. The output is placed at the query positions, with zeros elsewhere. Attention operators with different subscripts are independently parameterized, and $[\cdot;\cdot]$ denotes feature-wise concatenation.

The initial content estimate introduces information at missing positions that can alter contextual interactions at observed positions. These contextual changes, in turn, provide information for content reconstruction. We model this dependency by constructing context conditioned on reconstructed content and feeding the integrated context back into content reconstruction.

\textbf{Initial Content Enrichment.} As reconstructed content will subsequently participate in contextual interactions, we first enrich the initial content estimate using two sources of contextual information. The original context $B^0$ is extracted from the partially observed input, whereas $B^1$ provides an initial reconstruction of context. We use $A^1$ to retrieve messages from both sources:
\begin{equation}
    U_i=\operatorname{Attn}_{u,i}(A^1,B^i;M,R),\quad i\in\{0,1\}.
    \label{eq:content_messages}
\end{equation}
The retrieved messages are integrated with the initial content estimate through a residual mapping:
\begin{equation}
    \widetilde{A}=[A^1+F_A([A^1;U_0;U_1])]_M,
    \label{eq:content_enrichment}
\end{equation}
where $F_A:\mathbb{R}^{3d}\rightarrow\mathbb{R}^{d}$ is a position-wise MLP. The enriched content $\widetilde{A}$ provides an estimate of the missing representations for subsequent context modeling.

\textbf{Content-Induced Context Modeling.} Incorporating reconstructed content into contextual interactions changes both the information available to observed positions and their attention distribution. To characterize the resulting changes in contextual messages, we compare attention over observed positions with attention over the entire valid sequence after introducing reconstructed content. For a given content estimate $A$, we compute:
\begin{equation}
\begin{aligned}
    C_o &= \operatorname{Attn}_c(B^0,B^0;R,R),\\
    C_j(A) &= \operatorname{Attn}_c(B^0,B^0+A;R,P).
\end{aligned}
    \label{eq:context_messages}
\end{equation}
Both computations use identical observed queries and shared attention parameters, with attention dropout disabled. The message difference $\Delta C(A)=C_j(A)-C_o$ characterizes how incorporating the current content estimate changes contextual interactions relative to those among observed positions.

For each observed query and attention head before output projection, when both regions are nonempty, partitioning the joint attention over observed and missing positions gives $c_j-c_o=\rho(c_{\mathrm{miss}}-c_o)$, where $\rho$ is the attention mass assigned to missing positions and $c_{\mathrm{miss}}$ is their normalized value average (Appendix~\ref{app:attention_identity}). The message difference thus captures the interaction between the attention assigned to reconstructed content and its message-level contrast with observed information. To incorporate these changes into the original contextual representations, we construct the content-conditioned context as
\begin{equation}
    B^c(A)=[B^0+F_B(\Delta C(A))]_R,
    \label{eq:context_construct}
\end{equation}
where $F_B:\mathbb{R}^{d}\rightarrow\mathbb{R}^{d}$ is a position-wise MLP with bias-free linear layers and a zero-preserving activation, satisfying $F_B(0)=0$.

\textbf{Context Integration and Content Feedback.} Let $B$ denote the preliminary context estimate supplied to the current co-reconstruction application. While $B^0$ preserves contextual information from the partially observed input, $B$ provides a reconstruction-based estimate and $B^c(A)$ captures contextual changes induced by the current content estimate. We integrate these sources using position-wise weights $(w_o,w_p,w_c)=\operatorname{softmax}(g([B^0;B;B^c(A)]))$, where $g:\mathbb{R}^{3d}\rightarrow\mathbb{R}^{3}$ is a position-wise gating network and $o,p,c$ index the original, preliminary, and content-conditioned context, respectively. We express context modeling and integration jointly as:
\begin{equation}
\mathcal{B}(A,B;B^0)=[w_o\odot B^0+w_p\odot B+w_c\odot B^c(A)]_R,
    \label{eq:context_join}
\end{equation}
where $\odot$ denotes multiplication with the position-wise weights broadcast over the feature dimension. Applying this operation to the enriched content $\widetilde{A}$ and initial context estimate $B^1$ yields $\widetilde{B}=\mathcal{B}(\widetilde{A},B^1;B^0)$.

The integrated context $\widetilde{B}$ incorporates contextual changes induced by $\widetilde{A}$. We feed this updated contextual information back into content reconstruction while retaining direct access to the original context, retrieving messages from $K_a=B^0$ and $K_f=\widetilde{B}$:
\begin{equation}
    V_x=\operatorname{Attn}_{v,x}(\widetilde{A},K_x;M,R),\quad x\in\{a,f\},
    \label{eq:feedback_messages}
\end{equation}
The content estimate is updated as:
\begin{equation}
    A^2=[\widetilde{A}+F_C([\widetilde{A};V_f;V_a])]_M,
    \label{eq:content_feedback}
\end{equation}
where $F_C$ follows the same architecture as $F_A$ with independent parameters.

\textbf{Context Re-computation.} Since the integrated context $\widetilde{B}$ is conditioned on $\widetilde{A}$, updating the content estimate also changes the information available for context modeling. We incorporate $A^2$ into context modeling and integration using the same parameters, yielding $B^2=\mathcal{B}(A^2,B^1;B^0)$. The reconstructed content and context form the modality representation $H^2=A^2+B^2$.

\subsection{Multimodal Co-Reconstruction}
\label{sec:mcr}

While content-context co-reconstruction models the dependencies between reconstruction targets within each modality, other modalities provide additional information through their observed and reconstructed representations. We incorporate both sources into content-context co-reconstruction by constructing two multimodal memories:
\begin{equation}
\begin{aligned}
    S_{\mathrm{obs}} &= \operatorname{Concat}_{\mathrm{seq},m\in\mathcal{M}}([B_m^0+\pi_m]_{R_m}),\\
    S_{\mathrm{rec}} &= \operatorname{Concat}_{\mathrm{seq},m\in\mathcal{M}}([H_m^2+\pi_m]_{P_m}),
\end{aligned}
    \label{eq:multimodal_memory}
\end{equation}
where $\pi_m\in\mathbb{R}^{L_m\times d}$ combines learnable positional and modality embeddings as $\pi_{m,i}=p_i+u_m$, with $p_i$ and $u_m$ denoting the embedding of position $i$ and modality $m$, respectively. The operator $\operatorname{Concat}_{\mathrm{seq}}$ concatenates representations along the sequence dimension, with $R_{\mathcal{M}}$ and $P_{\mathcal{M}}$ denoting the corresponding observed and valid positions in the concatenated memories.

The observed memory provides contextualized representations derived from available observations, whereas the reconstructed memory contains recovered content at missing positions and refined context at observed positions. Using $H_m^2$ as queries, each modality retrieves information from both memories:
\begin{equation}
\begin{aligned}
    O_m &= \operatorname{Attn}_{m,o}(H_m^2,S_{\mathrm{obs}};P_m,R_{\mathcal{M}}),\\
    Q_m &= \operatorname{Attn}_{m,r}(H_m^2,S_{\mathrm{rec}};P_m,P_{\mathcal{M}}).
\end{aligned}
    \label{eq:multimodal_retrieval}
\end{equation}
Here $O_m$ and $Q_m$ denote the observed-memory and reconstructed-memory messages, respectively. Both contain information from the current modality and other modalities. To incorporate this information into the two reconstruction targets according to their respective positions, we compute a status-aware update:
\begin{equation}
    \Delta_m=[F_m([H_m^2+e_m(M_m);O_m;Q_m])]_{P_m},
    \label{eq:multimodal_update}
\end{equation}
where $F_m$ follows the architecture of $F_A$ with independent parameters. The retrieved messages enrich the current content estimate and the decoder-derived context candidate for the second co-reconstruction application:
\begin{equation}
\begin{aligned}
    \bar{A}_m &= [A_m^2+\Delta_m]_{M_m},\\
    \bar{B}_m &= [B_m^1+\Delta_m]_{R_m}.
\end{aligned}
    \label{eq:multimodal_candidates}
\end{equation}

The updated content $\bar{A}_m$ introduces multimodal information into content-induced context modeling, while $\bar{B}_m$ incorporates it into context integration. Following Section~\ref{sec:crc}, we compute the integrated context $\mathcal{B}_m(\bar{A}_m,\bar{B}_m;B_m^0)$ and denote it by $\bar{B}_m^{\mathrm{int}}$. The feedback operation in Equations~\ref{eq:feedback_messages} and~\ref{eq:content_feedback} is then applied with $\bar A_m$ as the content input and $(B_m^0,\bar B_m^{\mathrm{int}})$ as the two context sources, yielding $A_m^3$. Context re-computation then yields $B_m^3=\mathcal{B}_m(A_m^3,\bar{B}_m;B_m^0)$. These operations share the corresponding parameters with content-context co-reconstruction within modality $m$. The final modality representation is $H_m^3=A_m^3+B_m^3$.

\subsection{Joint Training and Prediction}
\label{sec:training}
We use complete-input representations to supervise content and context reconstruction at selected module outputs. For a minibatch indexed by $\mathcal{D}$, the reconstruction loss over region $Z\in\{M,R\}$ at module output $k\in\{1,2,3\}$ is defined as
\begin{equation}
    \mathcal{L}_Z^k=\sum_{m\in\mathcal{M}}\frac{\sum_{b\in\mathcal{D}}\|[H_{b,m}^k-\operatorname{sg}(H_{b,m}^\star)]_{Z_{b,m}}\|_F^2}{d\max(1,N_{Z,m})},
    \label{eq:region_loss}
\end{equation}
where $Z_{b,m}$ denotes the position set of region type $Z$ for sample $b$ and modality $m$, and $N_{Z,m}=\sum_{b\in\mathcal{D}}|Z_{b,m}|$ counts the corresponding positions in the minibatch and $\operatorname{sg}(\cdot)$ denotes the stop-gradient operator. Normalizing each region separately accounts for the different numbers of missing and observed positions. The reconstruction objective is
\begin{equation}
    \mathcal{L}_{\mathrm{rec}}=\sum_{k=1}^{3}\beta_k(\mathcal{L}_M^k+\lambda_{\mathrm{ctx}}\mathcal{L}_R^k),
    \label{eq:reconstruction_loss}
\end{equation}
where $\beta_k\geq0$ weights the reconstruction losses at each module output and $\lambda_{\mathrm{ctx}}$ balances content and context reconstruction. By default, $(\beta_1,\beta_2,\beta_3)=(0.5,0,0.5)$, supervising the initial and final estimates directly.

For sentiment prediction, a shared MLP head $h$ operates on the concatenation of valid-position mean-pooled modality representations. We compute $\mathcal L_{\mathrm{inc}}=\ell(h(\operatorname{PoolConcat}(\{H_m^3\})),y)$ and $\mathcal L_{\mathrm{clean}}=\ell(h(\operatorname{PoolConcat}(\{H_m^\star\})),y)$, where $\operatorname{PoolConcat}$ denotes this pooling and concatenation operation and $\ell$ is the task loss. The overall training objective is
\begin{equation}
    \mathcal{L}=\mathcal{L}_{\mathrm{inc}}+\lambda_{\mathrm{rec}}\mathcal{L}_{\mathrm{rec}}+\lambda_{\mathrm{clean}}\mathcal{L}_{\mathrm{clean}},
    \label{eq:objective}
\end{equation}
where $\lambda_{\mathrm{rec}}$ and $\lambda_{\mathrm{clean}}$ weight reconstruction supervision and complete-input prediction supervision, respectively. The complete-input prediction loss jointly optimizes the shared encoders and prediction head. We employ the $\ell_1$ loss for sentiment regression and cross-entropy for emotion classification. During inference, C3R predicts sentiment from partially observed inputs and their missingness masks.

\section{Experiments}
\label{sec:experiments}

\subsection{Experimental Setup}
\label{sec:setup}

\textbf{Datasets and Metrics.} We evaluate C3R on CMU-MOSI \citep{zadeh2016mosi}, CMU-MOSEI \citep{zadeh2018multimodal}, CH-SIMS \citep{c3r_yu2020sims}, and IEMOCAP \citep{busso2008iemocap}, following existing dataset splits and evaluation protocols \citep{zhuang2026hyper,li2024corrkd}. We report positive/negative Acc-2 and weighted F1 on CMU-MOSI and CMU-MOSEI, and Acc-2 and weighted F1 on CH-SIMS. For IEMOCAP, we average both metrics across four binary emotion classification tasks.

\textbf{Feature Extraction.} Following existing feature extraction protocols \citep{zhuang2026hyper,wang2023dicmor,li2024umdf}, we obtain textual representations using BERT-base \citep{c3r_devlin2019bert} for CMU-MOSI and CMU-MOSEI, Chinese BERT-base \citep{cui2021pre} for CH-SIMS, and GloVe \citep{pennington2014glove} for IEMOCAP. Appendix~\ref{app:implementation} summarizes the modality-specific feature configurations.

\begin{table*}[!t]
\centering
\caption{Comparison on CMU-MOSI. Acc-2/F1 (\%) is reported. \textbf{Bold} and \underline{underline} mark first and second place.}
\label{tab:c3r_mosi_intra}
\small
\fontfamily{ptm}\selectfont
\setlength{\tabcolsep}{0.5pt}
\renewcommand{\arraystretch}{1.20}
\begin{tabular*}{\textwidth}{@{\extracolsep{\fill}}l*{10}{c}@{}}
\toprule
Method & 10\% & 20\% & 30\% & 40\% & 50\% & 60\% & 70\% & 80\% & 90\% & Avg \\
\midrule
ALMT & 80.90/81.30 & 77.60/77.90 & 75.20/75.50 & 73.10/73.90 & 68.20/69.70 & 64.50/66.80 & 61.80/65.30 & 60.40/\underline{65.50} & 57.30/\textbf{64.90} & 68.78/71.20 \\
LNLN & 81.20/81.62 & 79.22/79.53 & 77.29/77.56 & 76.01/76.31 & 73.37/73.70 & 69.00/69.19 & 65.95/65.95 & 62.75/62.56 & 56.50/56.32 & 71.25/71.42 \\
P-RMF & 82.62/82.89 & 79.57/80.97 & 76.83/\underline{79.27} & 75.46/\underline{77.71} & 73.02/73.33 & 68.75/68.64 & 66.16/64.69 & 62.04/60.76 & 59.45/56.66 & 71.54/71.66 \\
TF-Mamba & 81.86/81.87 & 80.49/80.56 & 77.74/77.85 & 76.07/76.16 & 75.00/75.15 & 68.60/68.79 & \underline{67.23}/\underline{67.41} & \underline{63.57}/63.77 & \underline{60.37}/60.59 & 72.33/72.46 \\
DEAR & 80.60/82.50 & 78.60/80.40 & 77.50/78.40 & 74.80/76.10 & 72.90/74.10 & 68.00/\underline{69.80} & 64.90/67.10 & 62.40/63.40 & 59.10/60.40 & 70.98/\underline{72.47} \\
SemMSA & \textbf{84.89}/\textbf{84.74} & \underline{81.55}/\underline{81.41} & \underline{78.79}/78.69 & \textbf{78.02}/\textbf{77.89} & \underline{75.58}/\underline{75.48} & \underline{69.03}/69.19 & 64.76/64.99 & 62.78/62.96 & 55.95/55.18 & \underline{72.37}/72.28 \\
\midrule
\textbf{C3R} & \underline{84.30}/\underline{84.23} & \textbf{82.32}/\textbf{82.28} & \textbf{80.49}/\textbf{80.41} & \underline{77.59}/77.51 & \textbf{76.07}/\textbf{76.21} & \textbf{74.54}/\textbf{74.70} & \textbf{71.19}/\textbf{71.36} & \textbf{67.38}/\textbf{67.55} & \textbf{63.87}/\underline{64.09} & \textbf{75.31}/\textbf{75.37} \\
\bottomrule
\end{tabular*}
\end{table*}

\begin{table*}[!t]
\centering
\caption{Comparison on CH-SIMS. Acc-2/F1 (\%) is reported. \textbf{Bold} and \underline{underline} mark first and second place.}
\label{tab:c3r_chsims_intra}
\small
\fontfamily{ptm}\selectfont
\setlength{\tabcolsep}{0.5pt}
\renewcommand{\arraystretch}{1.20}
\begin{tabular*}{\textwidth}{@{\extracolsep{\fill}}l*{10}{c}@{}}
\toprule
Method & 10\% & 20\% & 30\% & 40\% & 50\% & 60\% & 70\% & 80\% & 90\% & Avg \\
\midrule
HME & 78.56/78.98 & 76.59/77.42 & \underline{77.68}/\underline{77.59} & \underline{77.68}/\underline{78.23} & 77.24/\underline{77.96} & \underline{76.15}/76.03 & \underline{75.49}/\underline{75.23} & 72.76/\underline{72.12} & 69.37/64.40 & 75.72/\underline{75.33} \\
IIE & \underline{79.65}/\underline{79.78} & 77.02/76.95 & \underline{77.68}/\underline{77.59} & 76.81/76.98 & 77.02/76.95 & 75.71/\underline{76.30} & 74.84/74.48 & \underline{74.40}/71.96 & \underline{71.77}/65.53 & \underline{76.10}/75.17 \\
P-RMF & 77.24/78.88 & 76.23/77.46 & 75.66/75.89 & 75.32/76.30 & 73.61/74.83 & 72.12/73.32 & 71.58/72.22 & 69.51/70.35 & 66.77/\underline{67.54} & 73.12/74.09 \\
TF-Mamba & \underline{79.65}/78.79 & \underline{78.77}/\underline{77.88} & 75.93/74.72 & 75.49/73.72 & 75.71/73.61 & 73.09/69.44 & 71.77/67.46 & 71.55/66.58 & 65.21/60.87 & 74.13/71.45 \\
DEAR & 78.34/77.57 & 76.73/74.75 & 76.08/73.79 & 75.42/74.01 & \underline{78.16}/71.50 & 72.79/69.19 & 71.05/65.45 & 69.73/61.94 & 69.00/60.99 & 74.14/69.91 \\
\midrule
\textbf{C3R} & \textbf{80.53}/\textbf{80.38} & \textbf{80.96}/\textbf{80.78} & \textbf{79.21}/\textbf{79.46} & \textbf{79.21}/\textbf{79.39} & \textbf{79.21}/\textbf{79.06} & \textbf{77.46}/\textbf{77.61} & \textbf{77.02}/\textbf{76.46} & \textbf{75.71}/\textbf{75.83} & \textbf{73.09}/\textbf{67.74} & \textbf{78.04}/\textbf{77.41} \\
\bottomrule
\end{tabular*}
\end{table*}

\textbf{Baselines.} We compare C3R with ALMT \citep{zhang2023almt}, LNLN \citep{zhang2024lnln}, P-RMF \citep{zhu2025prmf}, TF-Mamba \citep{li2025tfmamba}, DEAR \citep{zou2026dear}, SemMSA \citep{li2026semmsa}, HME \citep{zhuang2026hyper}, IIE \citep{zhuang2026iie}, API \citep{wang2026api}, EBMC \citep{he2026ebmc}, and TMDC \citep{zhuang2026tmdc}.

\textbf{Implementation.} We randomly mask valid positions within each modality at a common missingness probability ranging from 10\% to 90\%. C3R uses single-layer temporal encoders and initial decoders and is trained with AdamW \citep{loshchilov2018decoupled} for 50 epochs with an effective batch size of 32. Appendix~\ref{app:implementation} provides the architecture and default training configurations.

\subsection{Comparison with State-of-the-Art Methods}
\label{sec:overall}

Tables~\ref{tab:c3r_mosi_intra} and~\ref{tab:c3r_chsims_intra} compare C3R with existing methods across nine missing rates. On CMU-MOSI, C3R improves average Acc-2 and F1 by 2.94 and 2.90 percentage points over the strongest baselines, respectively. Its F1 advantages reach 4.90 and 3.95 points at 60\% and 70\% missingness, where recovery relies on increasingly limited observations. On CH-SIMS, C3R achieves the highest Acc-2 and F1 at every evaluated rate, with average gains of 1.94 and 2.08 points. Figure~\ref{fig:C3R_overview} further shows average Acc-2/F1 improvements of 0.40/0.89 on IEMOCAP and 0.47/0.13 on CMU-MOSEI. The average improvements across all four datasets demonstrate the effectiveness of C3R under varying degrees of partial information loss. Detailed results are reported in Appendix~\ref{app:additional_results}.

\begin{figure*}[!t]
\centering
\begin{subfigure}[b]{.243\textwidth}\centering\includegraphics[width=\linewidth]{fig_plot_1.png}\caption{IEMOCAP Acc-2}\end{subfigure}\hfill
\begin{subfigure}[b]{.243\textwidth}\centering\includegraphics[width=\linewidth]{fig_plot_2.png}\caption{IEMOCAP F1}\end{subfigure}\hfill
\begin{subfigure}[b]{.243\textwidth}\centering\includegraphics[width=\linewidth]{fig_plot_3.png}\caption{MOSEI Acc-2}\end{subfigure}\hfill
\begin{subfigure}[b]{.243\textwidth}\centering\includegraphics[width=\linewidth]{fig_plot_4.png}\caption{MOSEI F1}\end{subfigure}
\caption{Performance comparison on IEMOCAP and CMU-MOSEI across varying within-modality missing rates.}
\label{fig:C3R_overview}
\end{figure*}

\subsection{Ablation Studies}
\label{sec:ablation}

\textbf{Dual-Target Reconstruction.} Table~\ref{tab:architecture} compares different reconstruction variants. With the same initial decoder, extending missing-only reconstruction to both content and context improves average F1 by 0.20 and 0.21 points on CMU-MOSI and CH-SIMS, respectively. Refining these initial estimates through intra-modal and multimodal co-reconstruction yields further gains of 1.77 and 0.70 points, with larger gains than those obtained by extending the initial reconstruction target alone. Removing context reconstruction supervision from C3R reduces F1 by 2.02 and 1.46 points.

\textbf{Intra- and Multimodal Co-Reconstruction.} Initial reconstruction establishes the representations for subsequent content-context interactions, with its removal reducing average F1 by 2.36 and 1.26 points on CMU-MOSI and CH-SIMS, respectively. Bypassing the intra-modal stage reduces F1 by 1.67 and 1.28 points, while bypassing multimodal co-reconstruction results in decreases of 2.54 and 1.98 points. Restricting both memories to the query modality reduces F1 by 1.99 and 1.59 points, respectively. The performance loss under self-modality retrieval shows that access to other modalities contributes to the refinement of the initial intra-modal estimates.

\textbf{Content-Context Interaction Mechanisms.} Replacing the message difference with the joint attention message reduces average F1 by 1.79 and 1.64 points on CMU-MOSI and CH-SIMS, respectively; the regional effects of the two message formulations are examined in Section~\ref{sec:mechanism_analysis}. Bypassing content feedback reduces F1 by 1.82 and 0.48 points, while replacing the original-context branch with preliminary context reduces F1 by 1.48 and 0.63 points. These results highlight the role of context feedback in content recovery, with CMU-MOSI exhibiting greater sensitivity to both modifications. General Transformer reconstruction also performs worse than explicit content-context co-reconstruction, with F1 decreases of 2.43 and 1.35 points. Appendix~\ref{app:ablation} details the ablation configurations.

\begin{table}[!htbp]
\centering
\caption{Reconstruction ablations (mean Acc-2/F1, \%).}
\label{tab:architecture}
\small
\setlength{\tabcolsep}{2pt}
\renewcommand{\arraystretch}{1.15}
\begin{tabular*}{\columnwidth}{@{\extracolsep{\fill}}lcc@{}}
\toprule
Variant & MOSI & CH-SIMS \\
\midrule
\multicolumn{3}{@{}l}{\textit{Reconstruction targets}} \\
Missing-Only Recon. & 73.34/73.40 & 76.73/76.50 \\
Initial Recon. Only & 73.51/73.60 & 77.00/76.71 \\
w/o Context Loss & 73.32/73.35 & 75.69/75.95 \\
\midrule
\multicolumn{3}{@{}l}{\textit{Reconstruction modules}} \\
w/o Initial Recon. & 72.98/73.01 & 76.17/76.15 \\
w/o Intra-modal & 73.59/73.70 & 76.12/76.13 \\
w/o Multimodal & 72.78/72.83 & 75.44/75.43 \\
\midrule
\multicolumn{3}{@{}l}{\textit{Content-context interactions}} \\
w/o Message Diff. & 73.53/73.58 & 75.83/75.77 \\
w/o Content Feedback & 73.44/73.55 & \underline{77.15}/\underline{76.93} \\
w/o Original Context & \underline{73.83}/\underline{73.89} & 76.90/76.78 \\
Transformer Recon. & 72.87/72.94 & 76.27/76.06 \\
\midrule
\multicolumn{3}{@{}l}{\textit{Cross-modal information}} \\
Self-Modality Memory & 73.31/73.38 & 75.76/75.82 \\
\midrule
\textbf{C3R} & \textbf{75.31}/\textbf{75.37} & \textbf{78.04}/\textbf{77.41} \\
\bottomrule
\end{tabular*}
\end{table}

\subsection{Analysis of Content-Context Co-Reconstruction}
\label{sec:mechanism_analysis}

\begin{table}[!t]
\centering
\caption{Complementarity of reconstruction directions and reconstructed regions (mean Acc-2/F1, \%).}
\label{tab:paths}
\small
\setlength{\tabcolsep}{2pt}
\renewcommand{\arraystretch}{1.10}
\begin{tabular*}{\columnwidth}{@{\extracolsep{\fill}}cccc@{}}
\toprule
\multicolumn{4}{@{}l}{\textit{Reconstruction directions}} \\
Correction & Feedback & MOSI & CH-SIMS \\
\midrule
$\times$ & $\times$ & 73.26/73.33 & \underline{76.39}/\underline{76.14} \\
$\checkmark$ & $\times$ & 73.05/73.12 & 75.88/75.79 \\
$\times$ & $\checkmark$ & \underline{73.36}/\underline{73.44} & 76.00/75.99 \\
$\checkmark$ & $\checkmark$ & \textbf{75.31}/\textbf{75.37} & \textbf{78.04}/\textbf{77.41} \\
\midrule
\multicolumn{4}{@{}l}{\textit{Reconstructed regions}} \\
Content & Context & MOSI & CH-SIMS \\
\midrule
$\times$ & $\times$ & 74.36/74.36 & 73.26/73.50 \\
$\checkmark$ & $\times$ & \underline{74.58}/\underline{74.65} & \underline{75.78}/\underline{75.78} \\
$\times$ & $\checkmark$ & 74.31/74.31 & 73.45/73.67 \\
$\checkmark$ & $\checkmark$ & \textbf{75.31}/\textbf{75.37} & \textbf{78.04}/\textbf{77.41} \\
\bottomrule
\end{tabular*}
\end{table}

\textbf{Interaction between Reconstruction Directions.} Content-context co-reconstruction involves two complementary directions: content-induced contextual correction and reconstructed-context feedback. The upper panel of Table~\ref{tab:paths} compares retrained configurations, retaining the original-context content update when reconstructed-context feedback is disabled. Contextual correction alone yields no F1 improvement, yet its inclusion increases the gain from reconstructed-context feedback from 0.11 to 2.25 points on CMU-MOSI and from $-0.15$ to 1.62 points on CH-SIMS. The positive interactions of 2.14 and 1.77 points indicate that contextual correction becomes particularly useful when the corrected context participates in content recovery.

\begin{figure*}[!t]
\begin{subfigure}[b]{.243\textwidth}\centering\includegraphics[width=\linewidth]{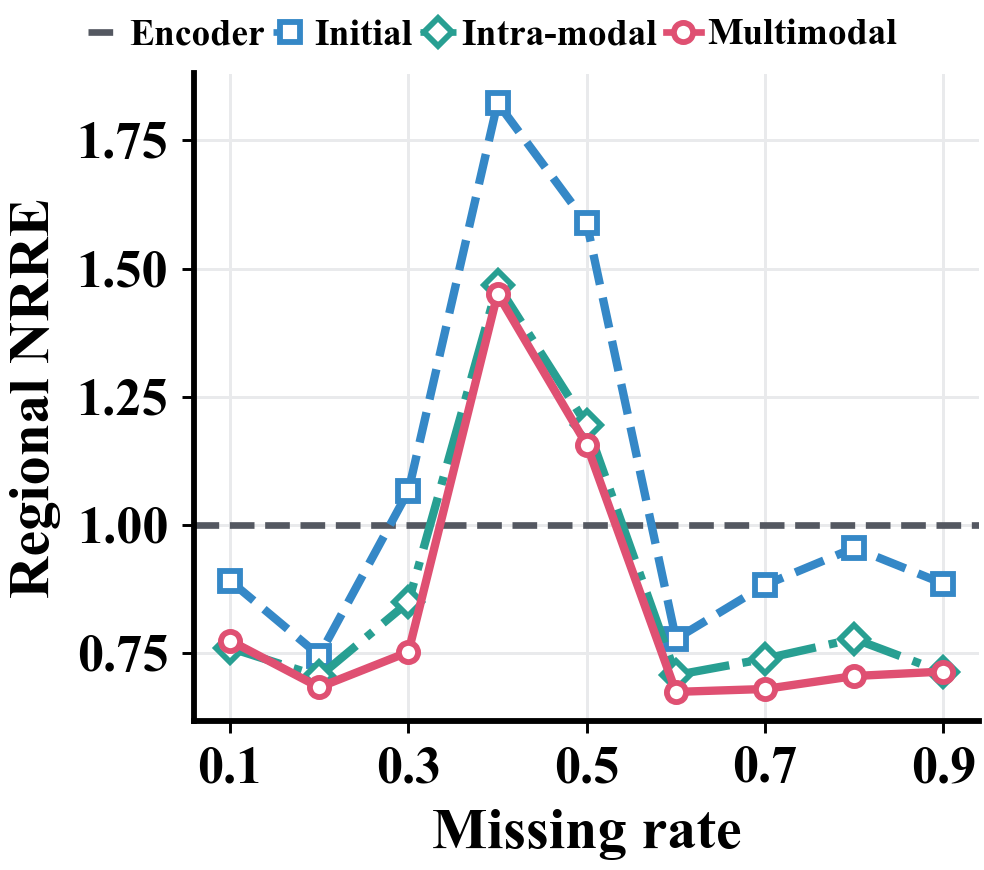}\caption{CMU-MOSI, content}\end{subfigure}\hfill
\begin{subfigure}[b]{.243\textwidth}\centering\includegraphics[width=\linewidth]{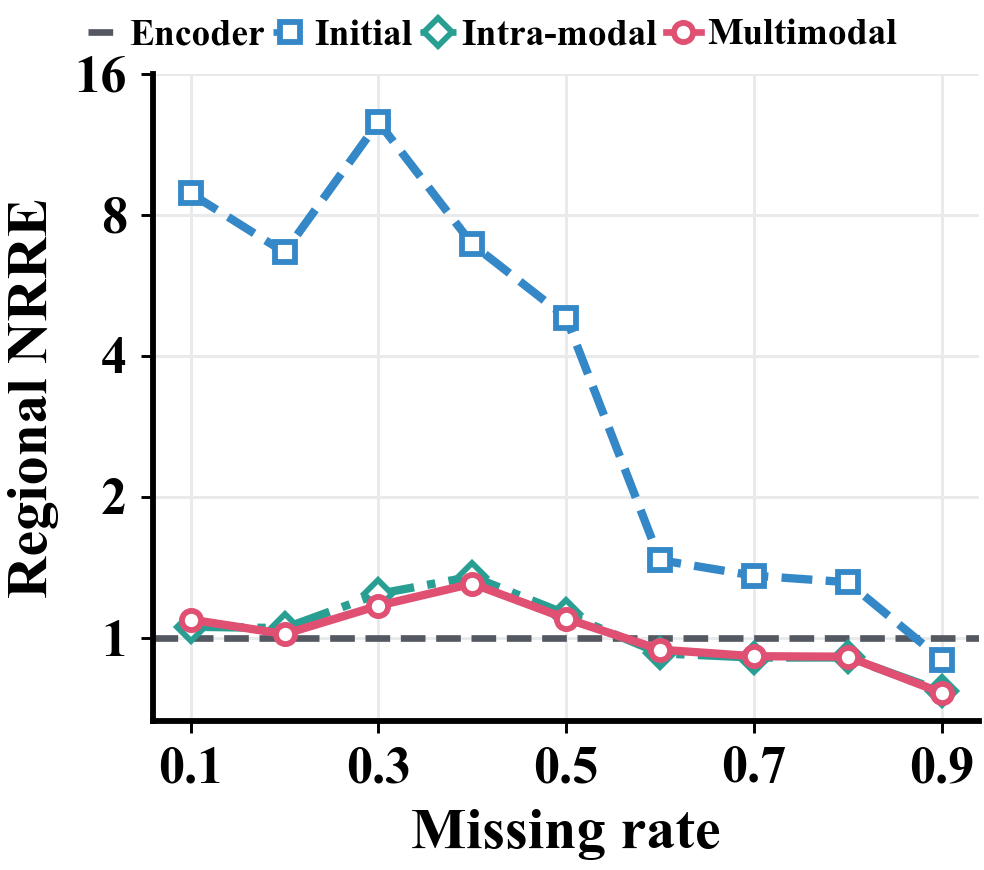}\caption{CMU-MOSI, context}\end{subfigure}\hfill
\begin{subfigure}[b]{.243\textwidth}\centering\includegraphics[width=\linewidth]{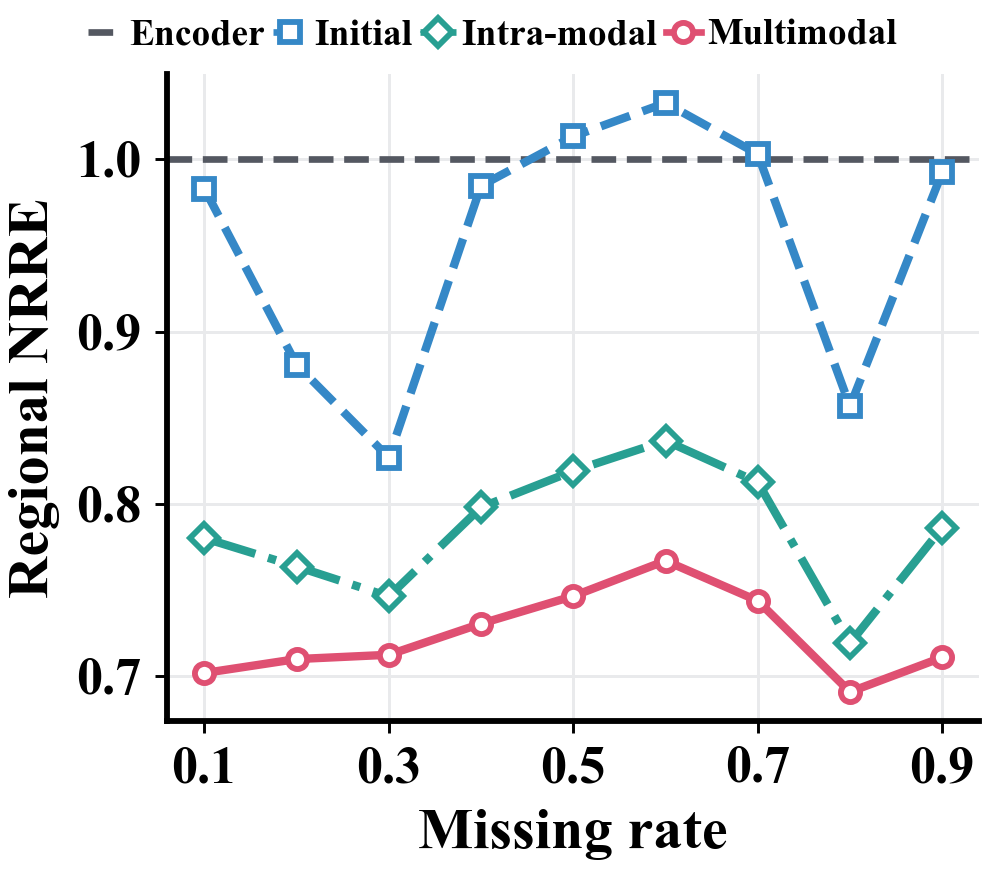}\caption{CH-SIMS, content}\end{subfigure}\hfill
\begin{subfigure}[b]{.243\textwidth}\centering\includegraphics[width=\linewidth]{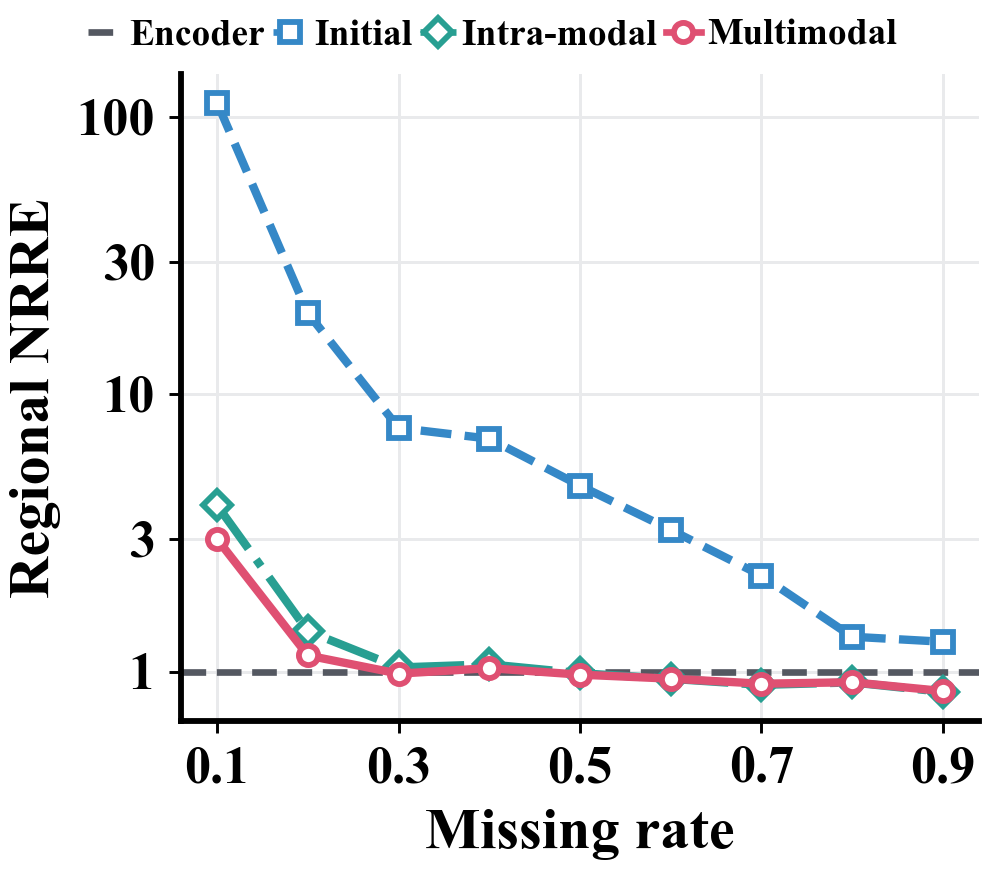}\caption{CH-SIMS, context}\end{subfigure}
\caption{Regional NRRE across reconstruction stages and missing rates, with logarithmic scales for context.}
\label{fig:regional}
\end{figure*}

\begin{figure*}[!t]
\begin{subfigure}[b]{.243\textwidth}\centering\includegraphics[width=\linewidth]{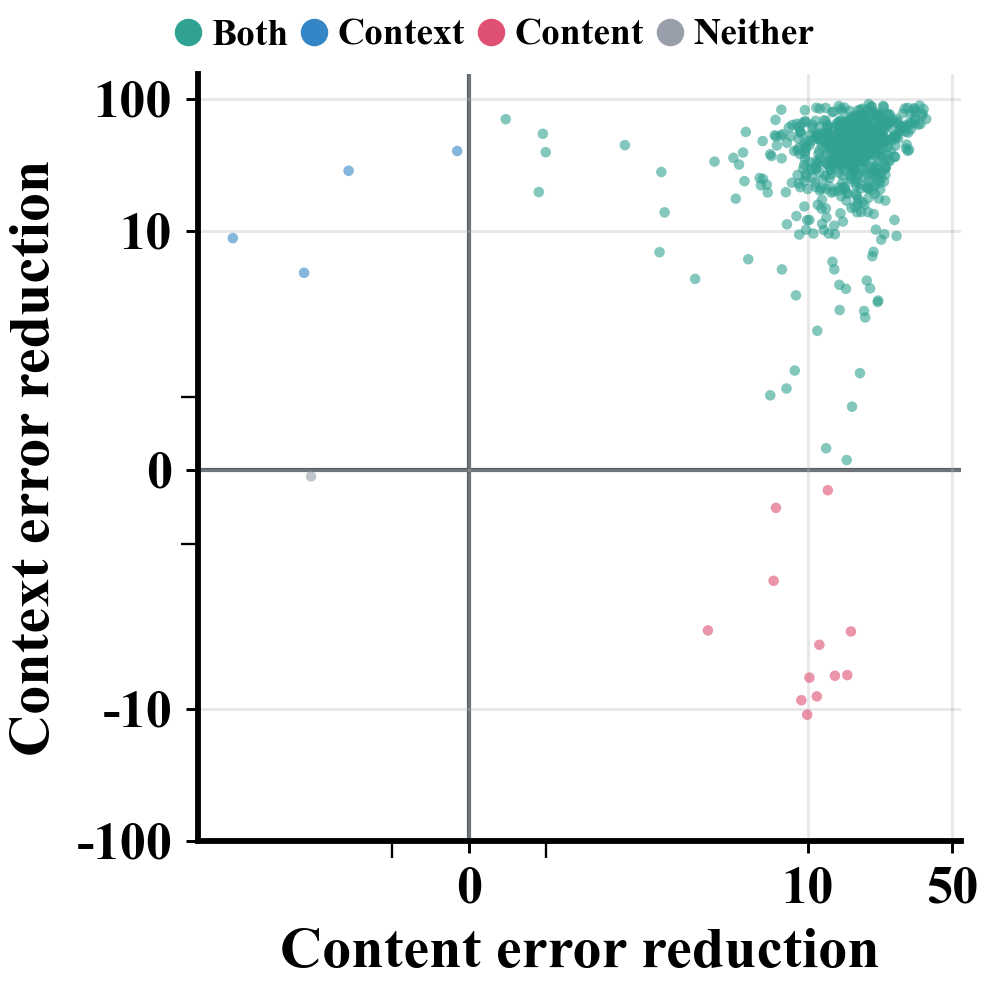}\caption{MOSI, 30\%}\end{subfigure}\hfill
\begin{subfigure}[b]{.243\textwidth}\centering\includegraphics[width=\linewidth]{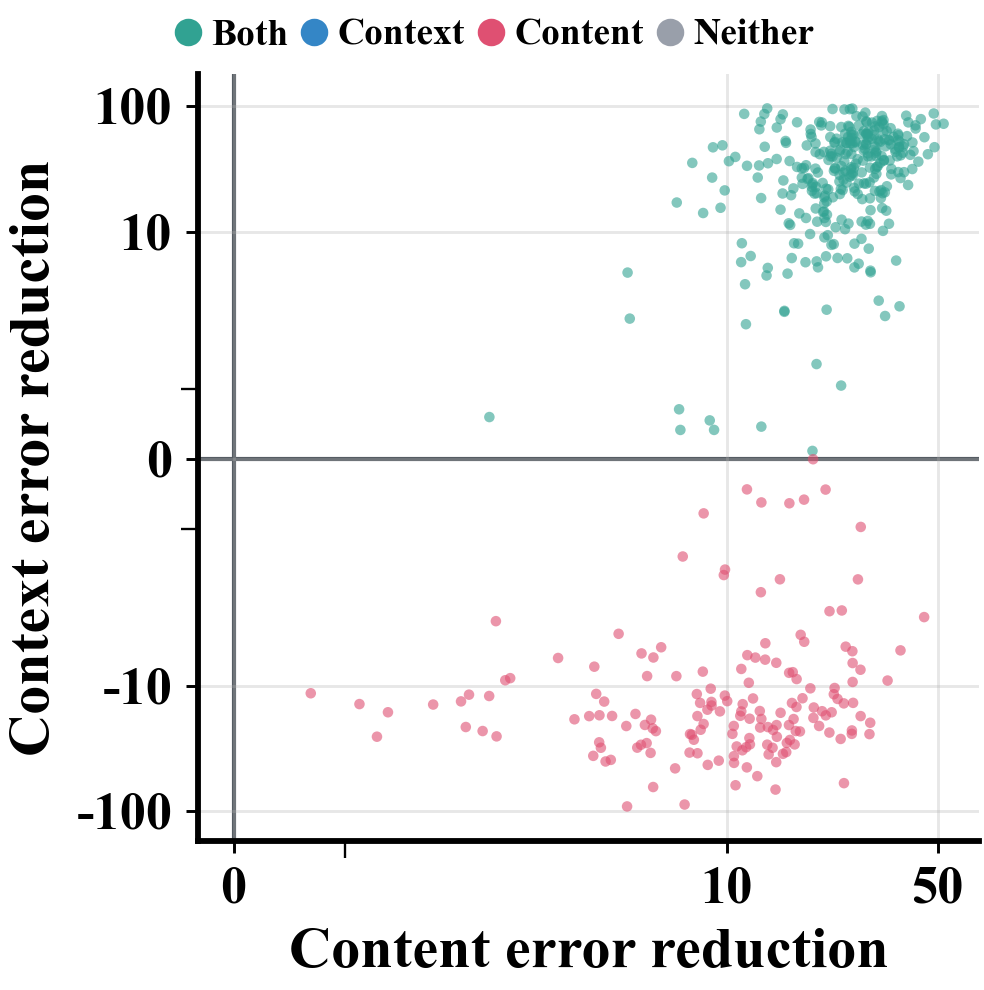}\caption{MOSI, 90\%}\end{subfigure}\hfill
\begin{subfigure}[b]{.243\textwidth}\centering\includegraphics[width=\linewidth]{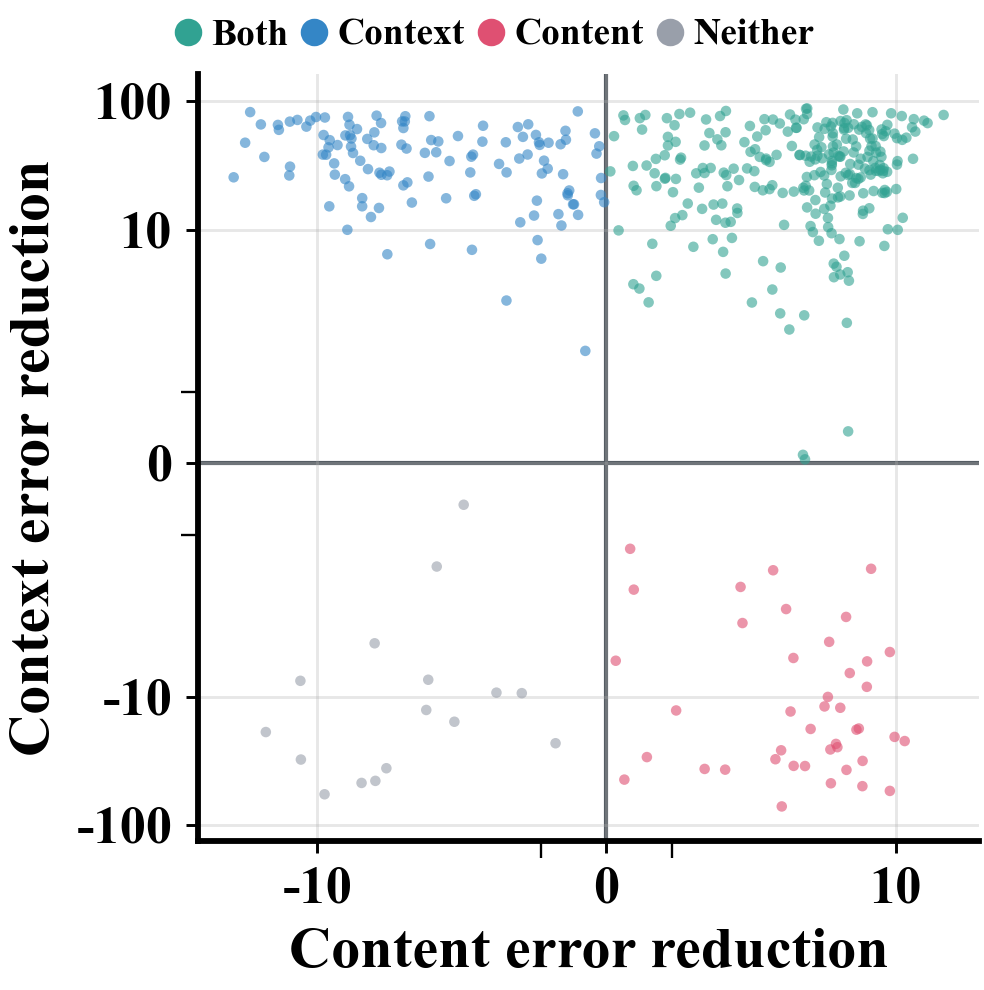}\caption{CH-SIMS, 30\%}\end{subfigure}\hfill
\begin{subfigure}[b]{.243\textwidth}\centering\includegraphics[width=\linewidth]{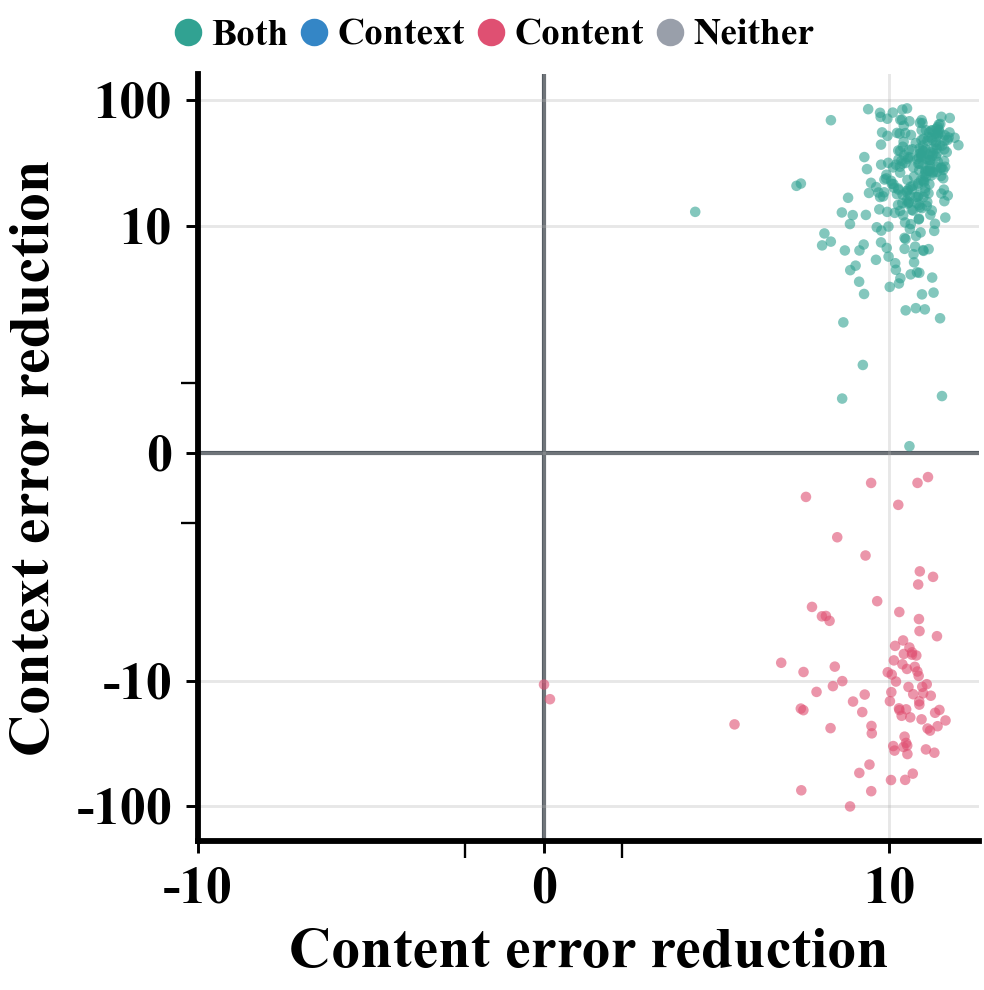}\caption{CH-SIMS, 90\%}\end{subfigure}
\caption{Utterance-level reductions (\%) in textual content and context errors from $H^1$ to $H^2$.}
\label{fig:paired}
\end{figure*}

\textbf{Content-Induced Context Modeling.} The message difference measures how the contextual message changes when reconstructed content is introduced. With model parameters fixed, using the message difference instead of the joint attention message yields median context error reductions of 14.70\% and 14.58\% in acoustic and visual representations before integration during intra-modal co-reconstruction, respectively. Appendix~\ref{app:message9} shows that the improvements after integration remain more pronounced in these two modalities than in text.

The content-conditioned representations are subsequently integrated with original and preliminary context. The integration weights in Appendix~\ref{app:gate} show that content-conditioned context receives the largest average weight across all modalities in both stages, while original context retains weights of 31.10\%--41.41\%. From intra-modal to multimodal co-reconstruction, the content-conditioned weights increase by 2.71, 3.92, and 5.15 points for text, audio, and vision, respectively. The increased weight of content-conditioned context comes primarily from preliminary context, while the weight of original context remains nearly unchanged.

\textbf{Regional Reconstruction Dynamics.} Figure~\ref{fig:regional} tracks normalized regional reconstruction error (NRRE), obtained by normalizing each modality's mean regional error by its corresponding model's encoder error and averaging across modalities. From initial reconstruction to intra-modal co-reconstruction, the mean relative reductions across missing rates reach 16.46\% and 17.39\% for content on CMU-MOSI and CH-SIMS, alongside context error reductions of 59.41\% and 70.59\%, respectively. The intra-modal stage therefore refines both initial reconstruction estimates, with larger relative reductions in contextual error.

As shown in Appendix~\ref{app:mechanism_protocol}, removing context reconstruction supervision leaves final content NRRE nearly unchanged, from 0.843 to 0.833 on CMU-MOSI and from 0.724 to 0.722 on CH-SIMS, whereas context NRRE increases from 1.025 to 3.540 and from 1.195 to 2.900, respectively. F1 decreases by 2.02 and 1.46 points, respectively, alongside the deterioration in contextual NRRE.

\textbf{Sample-Level Co-Reconstruction.} Beyond regional errors, we examine whether content and context improve simultaneously within individual utterances. Figure~\ref{fig:paired} presents paired textual error reductions from $H^1$ to $H^2$. Both errors decrease in 97.36\% and 65.84\% of CMU-MOSI utterances at 30\% and 90\% missingness, with corresponding proportions of 60.00\% and 74.07\% on CH-SIMS. The cross-modal analysis in Appendix~\ref{app:cases} shows that among utterance-rate pairs with both regions present in all modalities, 97.54\% exhibit joint error reductions in at least two modalities and 73.69\% in all three, extending the observed regional improvements to individual multimodal samples.

\textbf{Predictive Complementarity of Reconstructed Regions.} Following the context restoration analysis in Figure~\ref{fig:motivation}, we examine the predictive value of representations reconstructed from incomplete inputs using a fixed trained model and prediction head. The lower panel of Table~\ref{tab:paths} combines content and context from $H^0$ and $H^3$, with further analysis in Appendix~\ref{app:predictive_value}. Replacing original context alone produces marginal F1 changes, whereas introducing reconstructed context alongside reconstructed content improves F1 by 0.72 and 1.63 points on CMU-MOSI and CH-SIMS, respectively. The positive interactions of 0.77 and 1.46 points show that reconstructed context becomes more predictive in combination with reconstructed content, consistent with the complementarity between reconstruction directions.

\section{Conclusion}
\label{sec:conclusion}

We presented C3R, a content-context co-reconstruction framework that jointly reconstructs missing content and degraded context by modeling their interdependence within modalities and incorporating complementary information across modalities. Experiments on four benchmarks demonstrate improved average prediction performance across varying within-modality missing rates. Further analyses show that contextual correction and reconstructed-context feedback reinforce one another, and that the reconstructed regions jointly improve sentiment prediction.

\section*{AI Use Statement}
OpenAI's ChatGPT was used to assist with manuscript drafting and language refinement, paper organization and layout, refinement of technical formulations and mathematical derivations based on the authors' proposed methodology, code refinement, and the presentation and analysis of experimental results. The authors reviewed and verified the AI-assisted outputs and take full responsibility for the content of the paper.

\section*{Impact Statement}
This work advances multimodal learning under partial information loss, with potential applications in affective computing, human-computer interaction, and multimodal accessibility. Improving the robustness of sentiment and emotion analysis under incomplete observations may facilitate more reliable affective understanding in real-world environments. Practical applications involving human affective data require consideration of privacy, informed consent, and potential biases in sentiment and emotion predictions.

\bibliography{reference}
\bibliographystyle{icml2027}

\clearpage
\appendix
\onecolumn

\section{Predictive Value of Context Restoration}
\label{app:diagnosis}
Figure~\ref{fig:motivation} examines the predictive value of restoring contextual representations at observed positions under partial information loss. For each incomplete input and its complete counterpart on CMU-MOSI and CMU-MOSEI, we construct: $H_m^{\mathrm{obs}}=[H_m^0]_{M_m}+[H_m^\star]_{R_m}$. We compare this representation with the original incomplete and complete representations using the same prediction head. Figure~\ref{fig:motivation} reports the mean and standard deviation of weighted F1 over three random runs. Restoring context improves F1 at all nine missing rates on both datasets.

\section{Experimental Protocols}
\label{app:evaluation}
\subsection{Missingness and Evaluation}
We evaluate nine within-modality missing probabilities, $r\in\{0.1,0.2,\ldots,0.9\}$. Missing positions are randomly sampled from valid positions, excluding padding and special tokens from reconstruction and pooling. Training masks are resampled, whereas evaluation masks are fixed for each sample and modality.

\subsection{Evaluation Metrics}
We report positive/negative binary accuracy (Acc-2) and weighted F1 on CMU-MOSI and CMU-MOSEI, and binary accuracy and weighted F1 on CH-SIMS. For IEMOCAP, we compute both metrics separately for each of the four binary emotion tasks and report their arithmetic means. The Avg column in each comparative table is the arithmetic mean across the nine missing rates.

\subsection{Model Selection and Repeated Runs}
For C3R, the checkpoint with the lowest validation loss is selected for evaluation. The main comparative results are obtained from a single run. Figure~\ref{fig:multiple_runs} additionally reports the mean and standard deviation across three independent runs with different random seeds.

\subsection{Baseline Provenance}
For CMU-MOSI, the results of LNLN~\citep{zhang2024lnln}, P-RMF~\citep{zhu2025prmf}, TF-Mamba~\citep{li2025tfmamba}, and SemMSA~\citep{li2026semmsa} are obtained from SemMSA~\citep{li2026semmsa}. The CMU-MOSEI results of LNLN~\citep{zhang2024lnln}, P-RMF~\citep{zhu2025prmf}, and TF-Mamba~\citep{li2025tfmamba}, together with the CH-SIMS results of P-RMF~\citep{zhu2025prmf} and TF-Mamba~\citep{li2025tfmamba}, are also obtained from SemMSA~\citep{li2026semmsa}. The results of ALMT~\citep{zhang2023almt} and DEAR~\citep{zou2026dear} on CMU-MOSI and CMU-MOSEI, and those of HME~\citep{zhuang2026hyper}, IIE~\citep{zhuang2026iie}, and DEAR~\citep{zou2026dear} on CH-SIMS, are taken from their respective original papers. On IEMOCAP, HME~\citep{zhuang2026hyper}, IIE~\citep{zhuang2026iie}, API~\citep{wang2026api}, EBMC~\citep{he2026ebmc}, and TMDC~\citep{zhuang2026tmdc} are reproduced using their publicly available implementations under the same experimental settings as C3R.

\section{Additional Comparative Results}
\label{app:additional_results}
Tables~\ref{tab:c3r_mosei_intra} and \ref{tab:c3r_iemocap_intra} provide the per-rate results for CMU-MOSEI and IEMOCAP summarized in Figure~\ref{fig:C3R_overview}.
\subsection{CMU-MOSEI}
Table~\ref{tab:c3r_mosei_intra} presents the results across nine missing rates. C3R achieves the highest average Acc-2 and F1, with gains of 0.47 and 0.13 percentage points over the strongest baselines, respectively. It leads in Acc-2 at eight rates and in F1 at five rates. At 90\% missingness, DEAR achieves the highest Acc-2 and P-RMF achieves the highest F1.

\par\medskip
\noindent\begin{minipage}{\linewidth}
\centering
\captionof{table}{Comparison on CMU-MOSEI. Acc-2/F1 (\%) is reported. \textbf{Bold}: best; \underline{underline}: second best.}
\label{tab:c3r_mosei_intra}
\small
\setlength{\tabcolsep}{0.5pt}
\renewcommand{\arraystretch}{1.20}
\begin{tabular*}{\textwidth}{@{\extracolsep{\fill}}l*{10}{c}@{}}
\toprule
Method & 10\% & 20\% & 30\% & 40\% & 50\% & 60\% & 70\% & 80\% & 90\% & Avg \\
\midrule
ALMT  & 84.10/84.20 & 82.70/82.80 & 80.90/81.20 & 79.40/79.70 & 77.40/77.70 & 75.00/75.40 & 71.60/72.20 & 68.20/69.10 & 61.40/63.30 & 75.63/76.18 \\
LNLN  & 83.32/83.66 & 81.70/81.95 & 80.11/80.44 & 78.49/78.98 & 76.44/77.23 & 73.82/75.03 & 71.55/73.49 & 68.62/71.83 & 64.83/\underline{70.60} & 75.43/77.02 \\
P-RMF  & 83.98/84.37 & 82.97/\underline{83.37} & 81.26/81.86 & 79.97/80.74 & 78.62/79.49 & 76.11/\underline{77.58} & 74.64/\textbf{75.88} & 70.75/\underline{73.03} & 67.86/\textbf{71.51} & 77.35/\underline{78.65} \\
TF-Mamba  & 83.16/83.03 & 82.55/82.40 & 80.82/80.58 & 80.02/79.80 & 78.59/78.34 & 75.89/75.63 & 73.50/73.26 & 70.34/70.16 & 64.75/64.87 & 76.62/76.45 \\
DEAR  & \underline{84.30}/\underline{84.90} & \underline{83.20}/83.30 & \underline{82.30}/\textbf{82.90} & \underline{81.40}/\underline{80.90} & \underline{79.60}/\textbf{79.80} & \underline{77.90}/76.80 & \underline{75.50}/74.70 & \underline{73.20}/71.80 & \textbf{70.00}/69.60 & \underline{78.60}/78.30 \\
\midrule
\textbf{C3R}  & \textbf{85.66}/\textbf{85.49} & \textbf{84.04}/\textbf{83.94} & \textbf{82.66}/\underline{82.71} & \textbf{81.89}/\textbf{81.49} & \textbf{79.86}/\underline{79.50} & \textbf{78.29}/\textbf{77.97} & \textbf{75.65}/\underline{75.53} & \textbf{73.97}/\textbf{73.06} & \underline{69.62}/69.33 & \textbf{79.07}/\textbf{78.78} \\
\bottomrule
\end{tabular*}
\end{minipage}\par\medskip

\subsection{IEMOCAP}
Table~\ref{tab:c3r_iemocap_intra} reports the results on the four binary emotion tasks. C3R improves average Acc-2 and F1 by 0.40 and 0.89 percentage points, respectively. It achieves the highest F1 at every missing rate and shares the highest Acc-2 with TMDC at 30\% missingness. At 90\% missingness, its F1 exceeds TMDC by 1.09 points.

\par\medskip
\noindent\begin{minipage}{\linewidth}
\centering
\captionof{table}{Comparison on IEMOCAP. Acc-2/F1 (\%) is reported. \textbf{Bold} and \underline{underline} mark first and second place.}
\label{tab:c3r_iemocap_intra}
\small
\setlength{\tabcolsep}{0.5pt}
\renewcommand{\arraystretch}{1.20}
\begin{tabular*}{\textwidth}{@{\extracolsep{\fill}}l*{10}{c}@{}}
\toprule
Method & 10\% & 20\% & 30\% & 40\% & 50\% & 60\% & 70\% & 80\% & 90\% & Avg \\
\midrule
HME  & 80.46/79.98 & 80.36/79.99 & 80.01/79.67 & 79.42/78.79 & 79.48/78.58 & 78.46/77.19 & 78.33/76.06 & 77.77/75.01 & 76.92/72.27 & 79.02/77.50 \\
IIE  & 81.10/80.66 & 80.68/\underline{80.11} & \underline{80.52}/\underline{79.76} & 79.98/\underline{79.21} & \underline{79.56}/78.64 & 79.32/77.74 & 78.60/77.05 & 77.99/74.97 & 76.81/72.41 & 79.40/\underline{77.84} \\
API  & 80.30/78.27 & 79.93/78.09 & 79.96/78.12 & 79.88/77.93 & 79.50/77.43 & 78.60/76.24 & 77.43/74.57 & 77.05/73.05 & 74.76/69.99 & 78.60/75.97 \\
EBMC  & 81.08/\underline{80.72} & 80.33/79.94 & 79.64/79.06 & 79.72/78.69 & 79.40/\underline{78.67} & \underline{79.34}/\underline{78.47} & 78.54/76.47 & 77.96/75.76 & 77.27/71.54 & 79.25/77.70 \\
TMDC  & \underline{81.13}/80.59 & \underline{81.16}/79.53 & \textbf{80.73}/78.98 & \underline{80.38}/78.50 & 79.53/78.35 & 79.02/77.61 & \underline{79.77}/\underline{77.36} & \underline{78.65}/\underline{75.81} & \underline{77.88}/\underline{73.62} & \underline{79.81}/77.82 \\
\midrule
\textbf{C3R}  & \textbf{81.34}/\textbf{81.02} & \textbf{81.29}/\textbf{80.23} & \textbf{80.73}/\textbf{79.96} & \textbf{80.86}/\textbf{79.75} & \textbf{80.28}/\textbf{79.26} & \textbf{80.54}/\textbf{79.03} & \textbf{79.98}/\textbf{78.05} & \textbf{78.97}/\textbf{76.58} & \textbf{77.91}/\textbf{74.71} & \textbf{80.21}/\textbf{78.73} \\
\bottomrule
\end{tabular*}
\end{minipage}\par\medskip

\subsection{Performance Across Independent Runs}
\label{app:multiple_runs}
Figure~\ref{fig:multiple_runs} shows the variation in Acc-2 and weighted F1 across three independent runs on each dataset.

\par\medskip
\noindent\begin{minipage}{\linewidth}
\captionsetup{type=figure}\centering
\begin{subfigure}[b]{.243\textwidth}\centering\includegraphics[width=\linewidth]{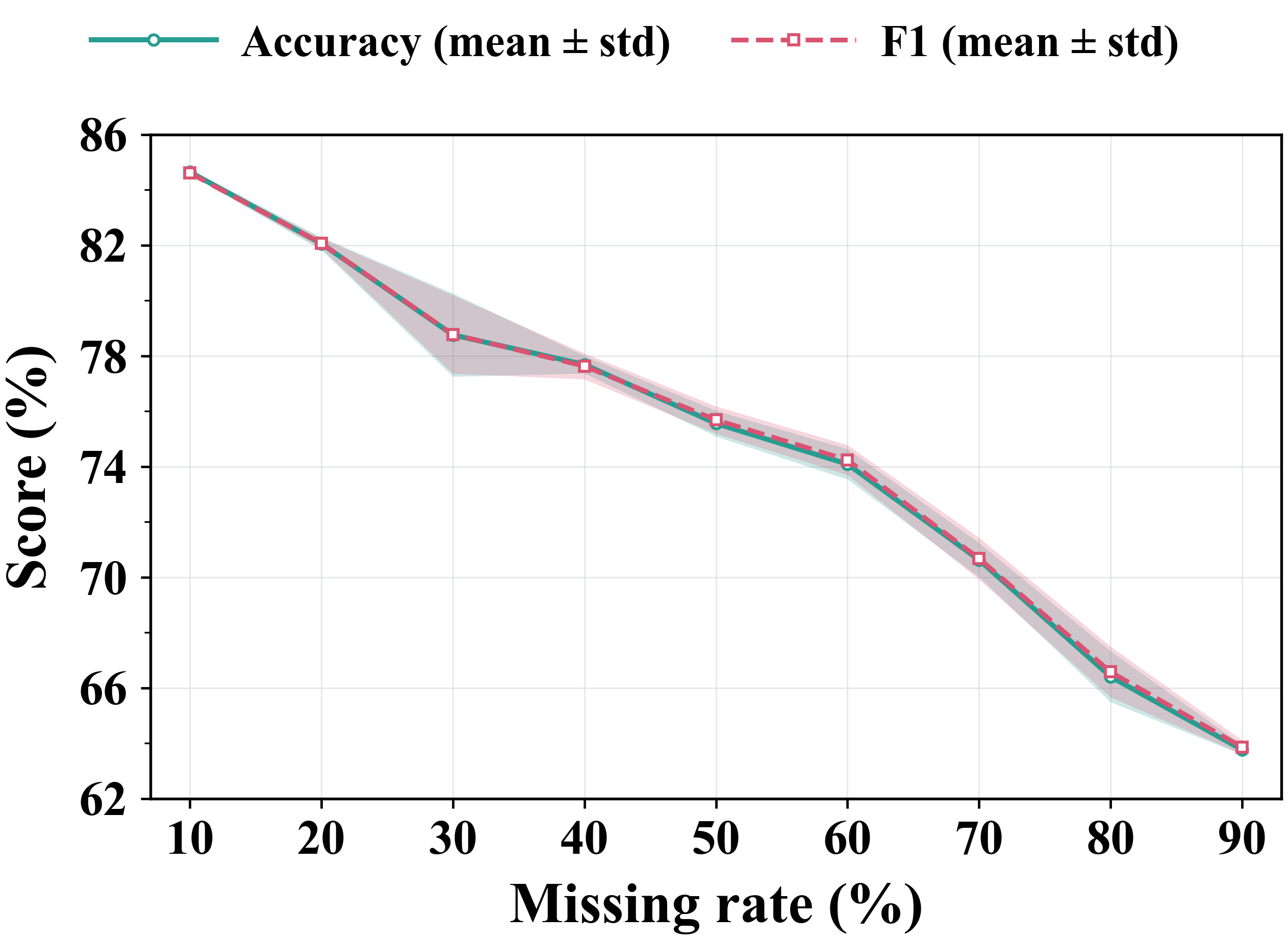}\caption{CMU-MOSI}\end{subfigure}\hfill
\begin{subfigure}[b]{.243\textwidth}\centering\includegraphics[width=\linewidth]{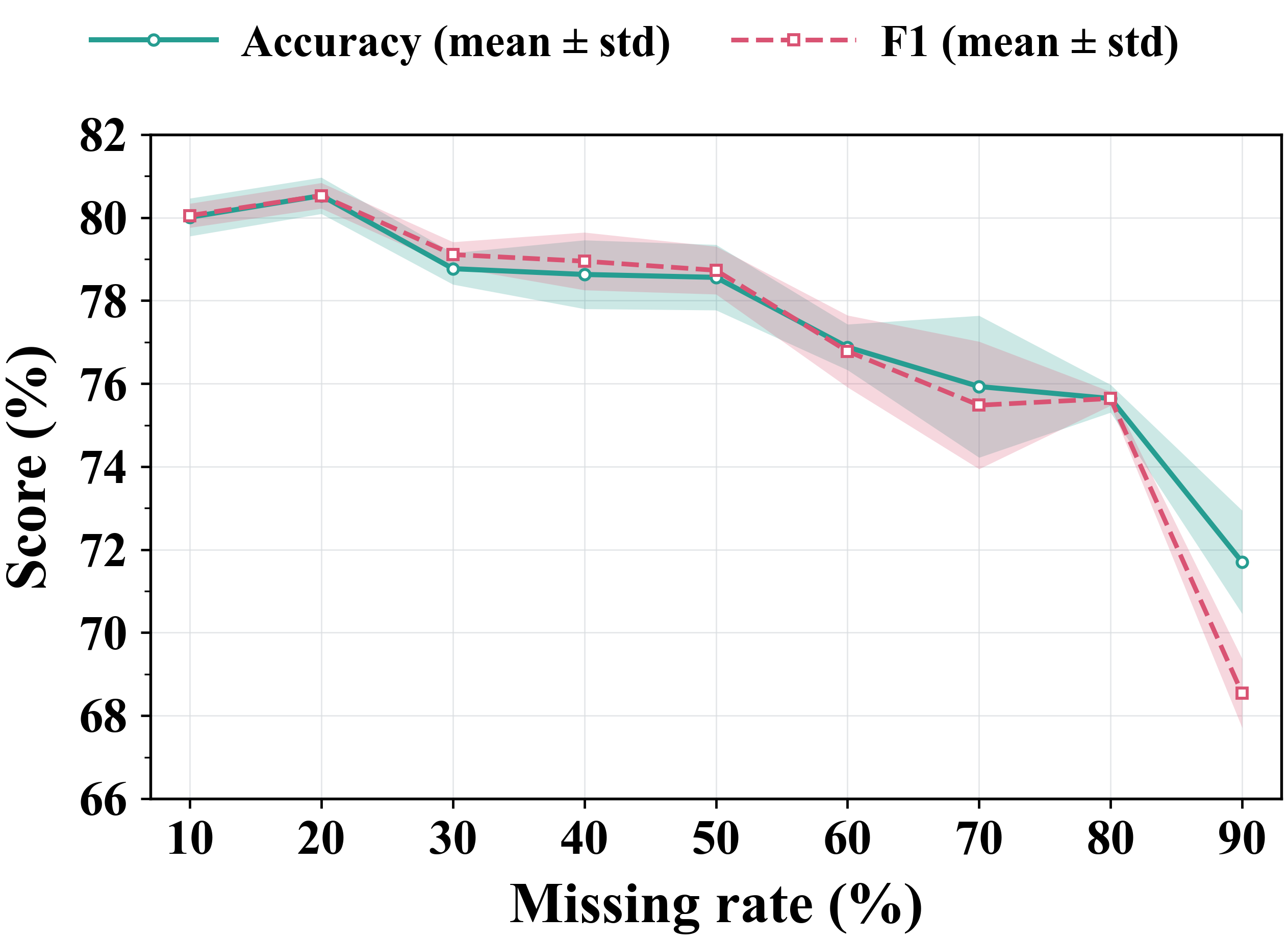}\caption{CH-SIMS}\end{subfigure}\hfill
\begin{subfigure}[b]{.243\textwidth}\centering\includegraphics[width=\linewidth]{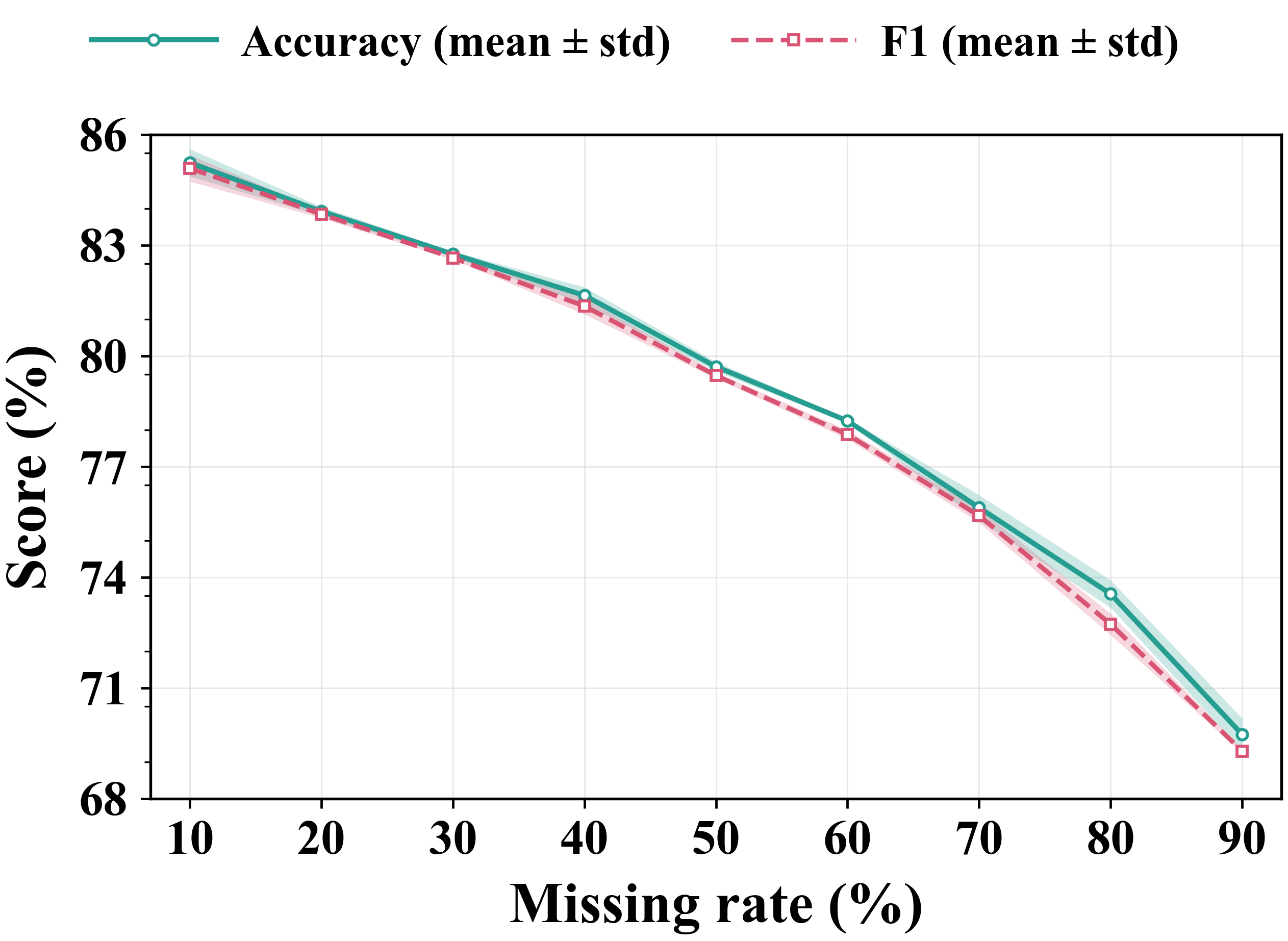}\caption{CMU-MOSEI}\end{subfigure}\hfill
\begin{subfigure}[b]{.243\textwidth}\centering\includegraphics[width=\linewidth]{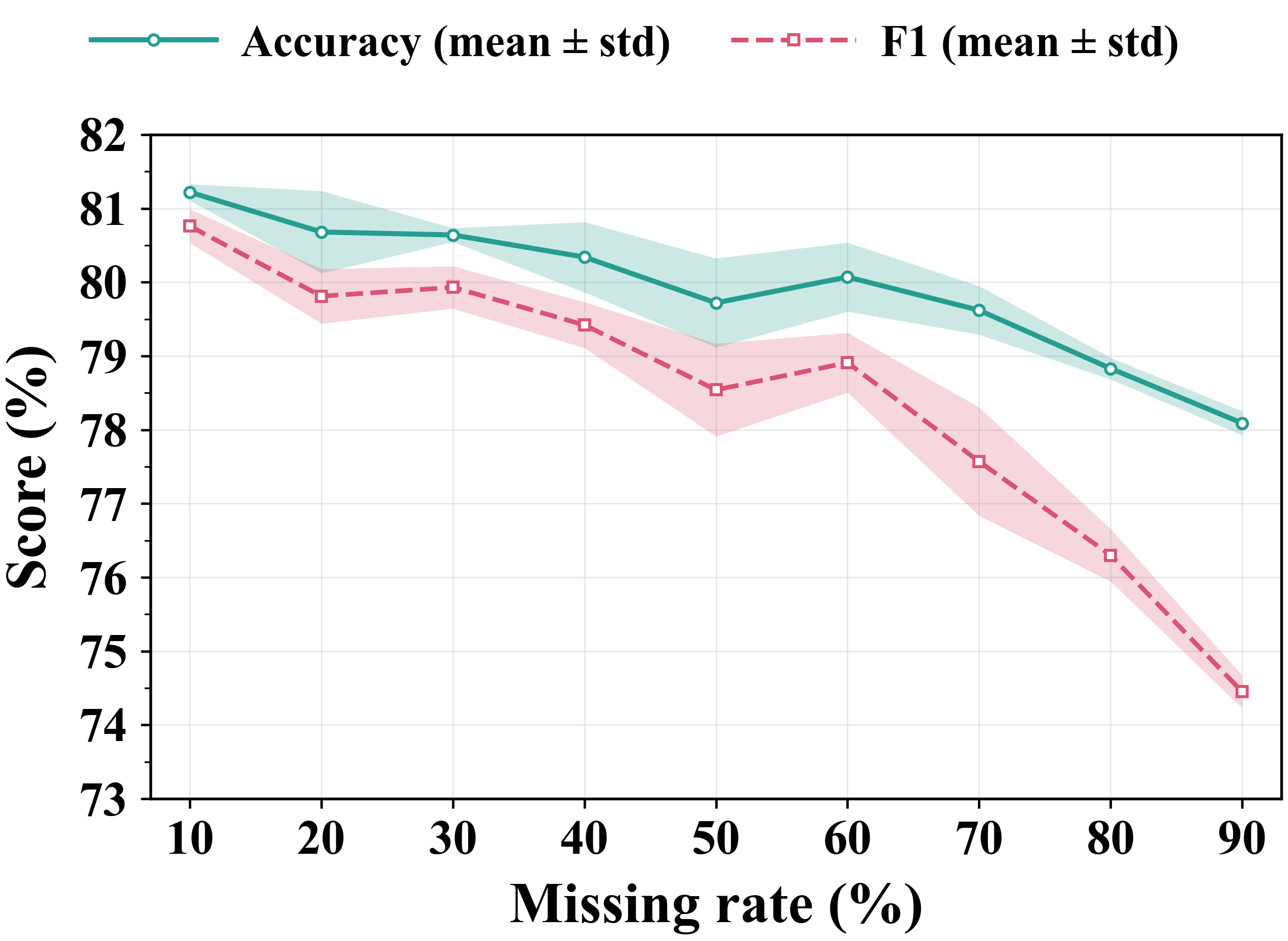}\caption{IEMOCAP}\end{subfigure}
\caption{Performance of C3R across three independent runs under varying within-modality missing rates. Lines and shaded regions represent the mean and standard deviation, respectively.}
\label{fig:multiple_runs}
\end{minipage}\par\medskip

The mean results remain competitive with the comparative methods across the four datasets, with clear advantages on CMU-MOSI and CH-SIMS.

\section{Architecture and Implementation Details}
\label{app:implementation}

\subsection{Input Representations and Valid Positions}

Table~\ref{tab:input_features} summarizes the input features. CMU-MOSI and CMU-MOSEI follow the aligned feature configuration of HME \citep{zhuang2026hyper}, with BERT-base \citep{c3r_devlin2019bert}, COVAREP acoustic features, and MTCNN/OpenFace visual features. CH-SIMS follows its original feature configuration, using Chinese BERT-base \citep{cui2021pre} and native-length acoustic and visual sequences. IEMOCAP uses the pre-extracted features from CMAD \citep{zhuang2025cmad}. All four datasets follow the training, validation, and test splits used by the corresponding baselines. 

\par\medskip
\noindent\begin{minipage}{\linewidth}
\centering
\captionof{table}{Input feature configurations and stored sequence lengths. T/A/V denote text, audio, and vision.}
\label{tab:input_features}
\small
\begin{tabular*}{\linewidth}{@{\extracolsep{\fill}}llllcc@{}}
\toprule
Dataset & Text & Audio & Vision & Dimensions (T/A/V) & Lengths (T/A/V) \\
\midrule
CMU-MOSI & BERT-base & COVAREP & MTCNN/OpenFace & 768/5/20 & 50/50/50 \\
CMU-MOSEI & BERT-base & COVAREP & MTCNN/OpenFace & 768/74/35 & 50/50/50 \\
IEMOCAP & GloVe & COVAREP & OpenFace & 300/74/35 & 20/20/20 \\
CH-SIMS & Chinese BERT & Librosa & OpenFace 2.0 & 768/33/709 & 39/400/55 \\
\bottomrule
\end{tabular*}
\end{minipage}\par\medskip

Input standardization uses statistics from the training split. For online textual encoding, masked tokens are replaced by \texttt{[UNK]} before BERT. Special tokens such as \texttt{[CLS]} and \texttt{[SEP]} may participate in BERT encoding and are excluded from the reconstruction and pooling position sets. For acoustic, visual, and pre-extracted textual inputs, masked features are set to zero before temporal encoding. CH-SIMS sequences are cropped to the valid lengths of the current minibatch without imposing a shared temporal grid. Encoder and decoder outputs outside the valid-position set are zeroed. Missing but valid positions remain part of the temporal encoder and decoder position sets.

\subsection{Temporal Encoding and Initial Decoding}
\label{app:encoder_decoder}
For each modality, the input projection maps its feature dimension in Table~\ref{tab:input_features} to the shared hidden width $d$. GELU and learnable positional and modality embeddings precede the temporal Transformer encoder $E_m$. The encoder has one layer in the default configuration, with four attention heads and feed-forward width $4d$. The same modality-specific encoder processes complete and incomplete inputs; dropout is disabled for the complete-input reference.

The initial reconstruction module $G_m$ is a modality-specific single-layer Transformer decoder. Its target sequence is $H_m^0+e_m(M_m)$, and its attention memory is $H_m^0$. Both sequences use the valid-position set $P_m$. The output $H_m^1$ is partitioned into $A_m^1=[H_m^1]_{M_m}$ and $B_m^1=[H_m^1]_{R_m}$. 

\subsection{Co-Reconstruction and Prediction Architecture}
\label{app:module_architecture}
The intra-modal stage uses initial content enrichment, contextual message construction, adaptive integration, content feedback, and context re-computation in sequence. The multimodal stage retrieves messages from the observed and reconstructed memories using $H_m^2$ as queries. Its residual update enriches $A_m^2$ and the preliminary context $B_m^1$, as defined in Equation~\ref{eq:multimodal_candidates}. The resulting candidates enter the shared contextual construction and feedback operations. Each regional output has width $d$, and the final sequence is $H_m^3=A_m^3+B_m^3$.

For prediction, valid-position mean pooling produces one $d$-dimensional vector per modality. Their concatenation has width $3d$ and is mapped by the shared two-layer task head through widths $3d\to2d\to o$, where $o=1$ for regression and $o=8$ for the four binary emotion tasks.

\subsection{Attention and Update Functions}

All attention operators in the co-reconstruction unit use four heads with explicit query and key position sets, and the key sequence also serves as the value sequence. The observed-only and joint contextual messages share attention parameters without attention dropout. Cross-modal retrieval uses separate parameters for each target modality and memory. Attention outputs are zero for empty position sets and invalid queries.

For an input pair $(\widetilde A_m,B_m^1)$, the two calls to $\mathcal B_m$ use $\widetilde A_m$ and $A_m^2$, respectively. For $(\bar A_m,\bar B_m)$ they use $\bar A_m$ and $A_m^3$. Within each application the input context estimate and original context stay fixed, while the joint message and gate are recomputed after feedback.

The three-input residual update functions $F_A$, $F_C$, and $F_m$ concatenate their three $d$-dimensional inputs, apply LayerNorm, a linear projection from $3d$ to $2d$, GELU, dropout, and a second linear projection from $2d$ to $d$. The co-reconstruction unit uses dropout probability 0.1 in its update functions. The mapping $F_B$ uses two bias-free linear layers and preserves zero input, ensuring the zero-message-difference property in \cref{eq:context_construct}. The context integration function $g$ maps the concatenated three context sources to three logits at each observed position. Within each modality, the contextual construction, adaptive integration, and feedback functions share parameters across the two co-reconstruction applications. Initial content enrichment is applied only before the first application. Each modality has its own unit and cross-modal update functions.

\subsection{Content-Induced Message Difference}
\label{app:attention_identity}
Consider one observed query and one attention head before output projection. Let $s_i$ and $v_i$ denote the key logit and projected value at position $i$. For nonempty observed and missing regions, define
\begin{equation}
Z_o=\sum_{i\in R}e^{s_i},\quad Z_m=\sum_{i\in M}e^{s_i},\quad \rho=\frac{Z_m}{Z_o+Z_m}.
\end{equation}
Because the query, observed keys and values, and attention parameters are shared, the observed-only logits are identical to their counterparts in the joint computation. With attention dropout disabled, define
\begin{equation}
c_o=\frac{\sum_{i\in R}e^{s_i}v_i}{Z_o},\qquad c_{\rm miss}=\frac{\sum_{i\in M}e^{s_i}v_i}{Z_m}.
\end{equation}
Partitioning the joint softmax gives
\begin{equation}
c_j=(1-\rho)c_o+\rho c_{\rm miss},\qquad c_j-c_o=\rho(c_{\rm miss}-c_o).
\label{eq:message_difference}
\end{equation}
Thus the message difference reflects both the attention mass assigned to missing positions and the contrast between their values and the observed-only message. The identity holds separately for each head; a shared output projection preserves the difference between the concatenated head outputs. If $M$ is empty, the two attention computations coincide and $\Delta C=0$. If $R$ is empty, there are no observed queries. The learned mapping in Equation~\ref{eq:context_construct} uses this message difference to construct a contextual update.

\subsection{Task Objectives and Optimization}

CMU-MOSI, CMU-MOSEI, and CH-SIMS use the $L_1$ regression objective for sentiment prediction. IEMOCAP uses a single task head with eight output logits, reshaped into four binary emotion predictions and optimized with cross-entropy. For each dataset, the same task head is used for incomplete-input and complete-input prediction. Reconstruction losses are averaged over the valid positions in each region across a minibatch and summed over modalities. Empty regions are skipped; they do not contribute to the reconstruction objective. The weights $\beta_k$ in Section~\ref{sec:training} determine the direct reconstruction supervision at each reconstruction level. All reconstruction modules, encoders, and the prediction head are optimized jointly. 

The implementation uses AdamW with linear warmup and decay, gradient accumulation, and gradient clipping. Online BERT and the remaining trainable parameters use separate learning rates. Table~\ref{tab:hyperparameters} summarizes the default configurations across datasets. The batch size is 32. The default stage weights are $(0.5,0,0.5)$, assigning direct reconstruction supervision to the initial and final outputs.

\par\medskip
\noindent\begin{minipage}{\linewidth}
\centering
\captionof{table}{Default architecture and optimization configurations of C3R.}
\label{tab:hyperparameters}
\small
\begin{tabular*}{\linewidth}{@{\extracolsep{\fill}}lcccc@{}}
\toprule
Hyperparameter & CMU-MOSI & CMU-MOSEI & IEMOCAP & CH-SIMS \\
\midrule
Hidden dimension $d$ & 192 & 256 & 96 & 192 \\
Temporal encoder layers & 1 & 1 & 1 & 1 \\
Initial decoder layers & 1 & 1 & 1 & 1 \\
Attention heads & 4 & 4 & 4 & 4 \\
Temporal feed-forward width & $4d$ & $4d$ & $4d$ & $4d$ \\
Network learning rate & $10^{-4}$ & $10^{-4}$ & $2\times10^{-4}$ & $10^{-4}$ \\
BERT learning rate & $2\times10^{-5}$ & $2\times10^{-5}$ & -- & $2\times10^{-5}$ \\
Training epochs & 50 & 50 & 50 & 50 \\
Effective batch size & 32 & 32 & 32 & 32 \\
Dropout & 0.1 & 0.1 & 0.1 & 0.1 \\
Weight decay & 0.01 & 0.01 & 0.01 & 0.01 \\
Warmup ratio & 0.1 & 0.1 & 0.1 & 0.1 \\
Gradient clipping & 1.0 & 1.0 & 1.0 & 1.0 \\
Clean prediction weight $\lambda_{\mathrm{clean}}$ & 0.5 & 0.5 & 0.5 & 0.5 \\
Reconstruction weight $\lambda_{\mathrm{rec}}$ & 0.1 & 0.1 & 0.1 & 0.03 \\
Context weight $\lambda_{\mathrm{ctx}}$ & 1.0 & 1.0 & 1.0 & 1.0 \\
Stage weights $(\beta_1,\beta_2,\beta_3)$ & $(0.5,0,0.5)$ & $(0.5,0,0.5)$ & $(0.5,0,0.5)$ & $(0.5,0,0.5)$ \\
\bottomrule
\end{tabular*}
\end{minipage}\par\medskip

\subsection{Hyperparameter Search and Computing Environment}
\label{app:search_environment}
Hyperparameters are selected separately for each dataset. Table~\ref{tab:search_space} summarizes the combined candidate ranges.
\par\medskip
\noindent\begin{minipage}{\linewidth}
\centering\small
\captionof{table}{Union of hyperparameter candidates across datasets. BERT learning rates apply to datasets with online BERT encoding.}
\label{tab:search_space}
\begin{tabular*}{\linewidth}{@{\extracolsep{\fill}}ll@{}}
\toprule
Hyperparameter & Candidate values \\
\midrule
Hidden dimension & $\{64,96,128,192,256,384\}$ \\
Module learning rate & $\{3,5,10,20,30\}\times10^{-5}$ \\
BERT learning rate & $\{3,5,10,20,30\}\times10^{-6}$ \\
$\lambda_{\mathrm{clean}}$ & $\{0,0.1,0.25,0.5,1\}$ \\
$\lambda_{\mathrm{rec}}$ & $\{0.001,0.003,0.01,0.03,0.1,0.3,1\}$ \\
$\lambda_{\mathrm{ctx}}$ & $\{0.1,0.25,0.5,1,2,4\}$ \\
$(\beta_1,\beta_2,\beta_3)$ & $\{(0.5,0,0.5),(0,0,1),(0.2,0.3,0.5),(1/3,1/3,1/3)\}$ \\
Dropout & $\{0,0.05,0.1,0.2,0.3\}$ \\
Encoder layers & $\{1,2,3\}$ \\
Decoder layers & $\{1,2\}$ \\
\bottomrule
\end{tabular*}
\end{minipage}\par\medskip

Experiments use PyTorch 1.12.1 with CUDA 11.3 and Transformers 4.30.2. Each training run uses a single NVIDIA RTX A6000 GPU with 48 GB of memory.

\subsection{Model Size}
Table~\ref{tab:c3r_parameter_counts} reports the total allocated parameters and the parameters receiving gradients for two dataset configurations. The two configurations differ in hidden width and textual encoding: CMU-MOSI includes online BERT, while IEMOCAP uses pre-extracted textual features.

\par\medskip
\noindent\begin{minipage}{\linewidth}
\centering
\small
\captionof{table}{Parameter counts for C3R on IEMOCAP and CMU-MOSI. M denotes millions of parameters.}
\label{tab:c3r_parameter_counts}
\begin{tabular}{lrrr}
\toprule
Dataset & Hidden width $d$ & Total parameters & Parameters receiving gradients \\
\midrule
IEMOCAP & 96 & 3.46M & 2.45M \\
CMU-MOSI & 192 & 123.22M & 118.62M \\
\bottomrule
\end{tabular}
\end{minipage}\par\medskip

\section{Detailed Ablation Studies}
\label{app:ablation}
The following configurations correspond to the ablations in Table~\ref{tab:architecture} and the reconstruction directions in the upper panel of Table~\ref{tab:paths}.

\subsection{Reconstruction Targets}
\label{app:targeted_mechanisms}
\textbf{Missing-Only Recon.} We retain the initial decoder and omit both subsequent co-reconstruction applications and memory retrieval. Reconstruction supervision is applied only at missing positions, and prediction uses $[H_m^1]_{M_m}+[H_m^0]_{R_m}$.

\textbf{Initial Recon. Only.} We retain the same decoder and supervise both reconstruction regions. Prediction uses $H_m^1$. Both initial-reconstruction variants use the combined level weight $\sum_{k=1}^3\beta_k$ and retain the incomplete- and complete-input prediction objectives.

\textbf{w/o Context Loss.} We remove the contribution of $\mathcal L_R^k$ at every reconstruction level while preserving the architecture and the remaining objectives.

\textbf{Initial Recon.} Only improves F1 over Missing-Only Recon. by 0.20 and 0.21 points on CMU-MOSI and CH-SIMS, respectively. C3R further improves F1 by 1.77 and 0.70 points through the subsequent co-reconstruction stages.

\subsection{Reconstruction Modules}
\textbf{w/o Initial Recon.} We bypass the initial decoder by setting $H_m^1=H_m^0$, retaining both subsequent reconstruction pathways.

\textbf{w/o Intra-modal.} We set $H_m^2=H_m^1$ and retain multimodal memory retrieval and the second co-reconstruction application.

\textbf{w/o Multimodal.} We bypass multimodal co-reconstruction and pool $H_m^2$ over valid positions before concatenating the modality vectors for prediction.

The objective coefficients remain unchanged. Table~\ref{tab:ablation_supervision} specifies the representations assigned to each supervision term. Weights associated with repeated outputs accumulate at that representation.
\par\medskip
\noindent\begin{minipage}{\linewidth}
\centering
\captionof{table}{Reconstruction supervision and prediction inputs of architectural variants.}
\label{tab:ablation_supervision}
\small
\begin{tabular*}{\linewidth}{@{\extracolsep{\fill}}lcccc@{}}
\toprule
 & \multicolumn{3}{c}{Reconstruction supervision} & Prediction \\
\cmidrule(lr){2-4}
Variant & $\beta_1$ & $\beta_2$ & $\beta_3$ & Input \\
\midrule
w/o Initial Recon. & $H^0$ & $H^2$ & $H^3$ & $H^3$ \\
w/o Intra-modal & $H^1$ & $H^1$ & $H^3$ & $H^3$ \\
w/o Multimodal & $H^1$ & $H^2$ & $H^2$ & $H^2$ \\
C3R & $H^1$ & $H^2$ & $H^3$ & $H^3$ \\
\bottomrule
\end{tabular*}
\end{minipage}\par\medskip

On both datasets, bypassing multimodal co-reconstruction produces the largest F1 decrease among the three module ablations. Bypassing intra-modal co-reconstruction also reduces F1.

\subsection{Content-Context Interactions}
\textbf{w/o Context Correction.} We set $B^c(A)=B^0$ in both co-reconstruction applications, retaining context integration and content feedback.

\textbf{w/o Message Diff.} We replace $C_j-C_o$ with $C_j$ in Equation~\ref{eq:context_construct} in both applications of the co-reconstruction unit. 

\textbf{w/o Content Feedback.} We bypass the content feedback update and use the preceding content estimate for context re-computation.

\textbf{w/o Recon. Feedback.} We replace the source of $V_f$ with $B^0$ while retaining $V_a$ and the content update function. 

\textbf{w/o Original Context.} We substitute $B^1$ for the direct $B^0$ branch, retaining the other reconstruction operations.

\textbf{Transformer Recon.} We replace the co-reconstruction unit with three Transformer blocks as a general attention-based reconstruction alternative.

The message-difference ablation reduces F1 by 1.79 and 1.64 points on CMU-MOSI and CH-SIMS. Bypassing content feedback reduces F1 by 1.82 and 0.48 points, respectively. Replacing the co-reconstruction unit with Transformer blocks reduces F1 by 2.43 and 1.35 points on CMU-MOSI and CH-SIMS, respectively.

\subsection{Cross-Modal Complementarity}
\textbf{Self-Modality Memory.} We restrict retrieval from $S_{\rm obs}$ and $S_{\rm rec}$ to entries belonging to the query modality. This restriction lowers F1 by 1.99 and 1.59 points on CMU-MOSI and CH-SIMS, compared with 2.54 and 1.98 points when the entire multimodal stage is bypassed.

\subsection{Joint Contribution of Correction and Feedback}
\label{app:additional_controls}
The upper panel of Table~\ref{tab:paths} examines the interaction between contextual correction and reconstructed-context feedback. Let $u$ indicate whether contextual correction is active and $v$ whether feedback incorporates reconstructed context. The four configurations are defined by $(u,v)=(0,0),(1,0),(0,1),(1,1)$. Disabling both directions combines w/o Context Correction and w/o Recon. Feedback. Let $F_{uv}^{\mathrm{dir}}$ denote average F1 across nine missing rates. The interaction $F_{11}^{\mathrm{dir}}-F_{10}^{\mathrm{dir}}-F_{01}^{\mathrm{dir}}+F_{00}^{\mathrm{dir}}$ is positive on both CMU-MOSI ($+2.14$ points) and CH-SIMS ($+1.77$ points). Without feedback from reconstructed context, correction changes F1 by $-0.21$ and $-0.35$ points; with feedback, its gains become 1.93 and 1.42 points, respectively.

\subsection{Effect of Context Reconstruction Supervision}\label{app:mechanism_protocol}
Table~\ref{tab:context_supervision_full} compares the final regional NRRE of C3R and the w/o Context Loss variant in Table~\ref{tab:architecture}, averaged across nine missing rates. NRRE is normalized by the corresponding model's encoder error. Removing context supervision changes content NRRE from 0.843 to 0.833 on CMU-MOSI and from 0.724 to 0.722 on CH-SIMS, while increasing context NRRE from 1.025 to 3.540 and from 1.195 to 2.900, respectively. The corresponding average F1 decreases are 2.02 and 1.46 points. 

\par\medskip
\noindent\begin{minipage}{\linewidth}
\centering\small
\captionof{table}{Mean final NRRE across nine missing rates. Each pair denotes w/o Context Loss and C3R.}
\label{tab:context_supervision_full}
\begin{tabular*}{\linewidth}{@{\extracolsep{\fill}}lcc@{}}
\toprule
Dataset & Content NRRE & Context NRRE \\
\midrule
MOSI & 0.833 / 0.843 & 3.540 / 1.025 \\
CH-SIMS & 0.722 / 0.724 & 2.900 / 1.195 \\
\bottomrule
\end{tabular*}
\end{minipage}\par\medskip

\section{Reconstruction Dynamics}
\label{app:measured_regional}
The regional reconstruction analysis in Figure~\ref{fig:regional} tracks content and context errors across reconstruction stages.

For a nonempty region $Z$ of example $b$ in modality $m$, the error relative to the complete-input representation is
\begin{equation}
    \varepsilon_{Z,m}^k(b)=\frac{1}{d|Z_{b,m}|}\sum_{i\in Z_{b,m}}\|H_{b,m,i}^k-H_{b,m,i}^\star\|_2^2.
    \label{eq:regional_analysis_error}
\end{equation}
For each modality, we normalize the mean regional error by its encoder counterpart and average the ratios across modalities to obtain $N_Z^k$. At each missing rate $r$, the relative reduction from $H^1$ to $H^2$ is $\Gamma_Z(r)=100(1-N_Z^2(r)/N_Z^1(r))$. Table~\ref{tab:regional_nrre} reports the arithmetic means of $N_Z^k(r)$ and $\Gamma_Z(r)$ over the nine missing rates.

\par\medskip
\noindent\begin{minipage}{\linewidth}
\centering\small
\captionof{table}{Average regional NRRE and relative error reductions across nine missing rates.}
\label{tab:regional_nrre}
\begin{tabular*}{\linewidth}{@{\extracolsep{\fill}}lrrrrrrrr@{}}
\toprule
Dataset & $N_M^1$ & $N_M^2$ & $N_M^3$ & $N_R^1$ & $N_R^2$ & $N_R^3$ & $\Gamma_M$ (\%) & $\Gamma_R$ (\%) \\
\midrule
MOSI & 1.068 & 0.879 & 0.843 & 4.990 & 1.038 & 1.025 & 16.46 & 59.41 \\
CH-SIMS & 0.953 & 0.785 & 0.724 & 17.657 & 1.340 & 1.195 & 17.39 & 70.59 \\
\bottomrule
\end{tabular*}
\end{minipage}\par\medskip

The initial contextual estimates exhibit higher NRRE than the initial content estimates on both datasets. Intra-modal co-reconstruction reduces these errors substantially, with mean relative reductions of 59.41\% and 70.59\% on CMU-MOSI and CH-SIMS, respectively, alongside reductions in content error. Multimodal co-reconstruction further decreases average content NRRE by 0.036 and 0.061 and context NRRE by 0.013 and 0.145 on CMU-MOSI and CH-SIMS, respectively.

\subsection{Sample-Level Co-Reconstruction Across Modalities}\label{app:cases}
Extending the textual analysis in Figure~\ref{fig:paired}, Figure~\ref{fig:joint_recovery} counts the modalities with simultaneous reductions in content and context errors within each utterance, from $H^1$ to $H^2$ and from $H^0$ to $H^3$.
\par\medskip
\noindent\begin{minipage}{\linewidth}
\captionsetup{type=figure}\centering
\begin{subfigure}[b]{.243\textwidth}\centering\includegraphics[width=\linewidth]{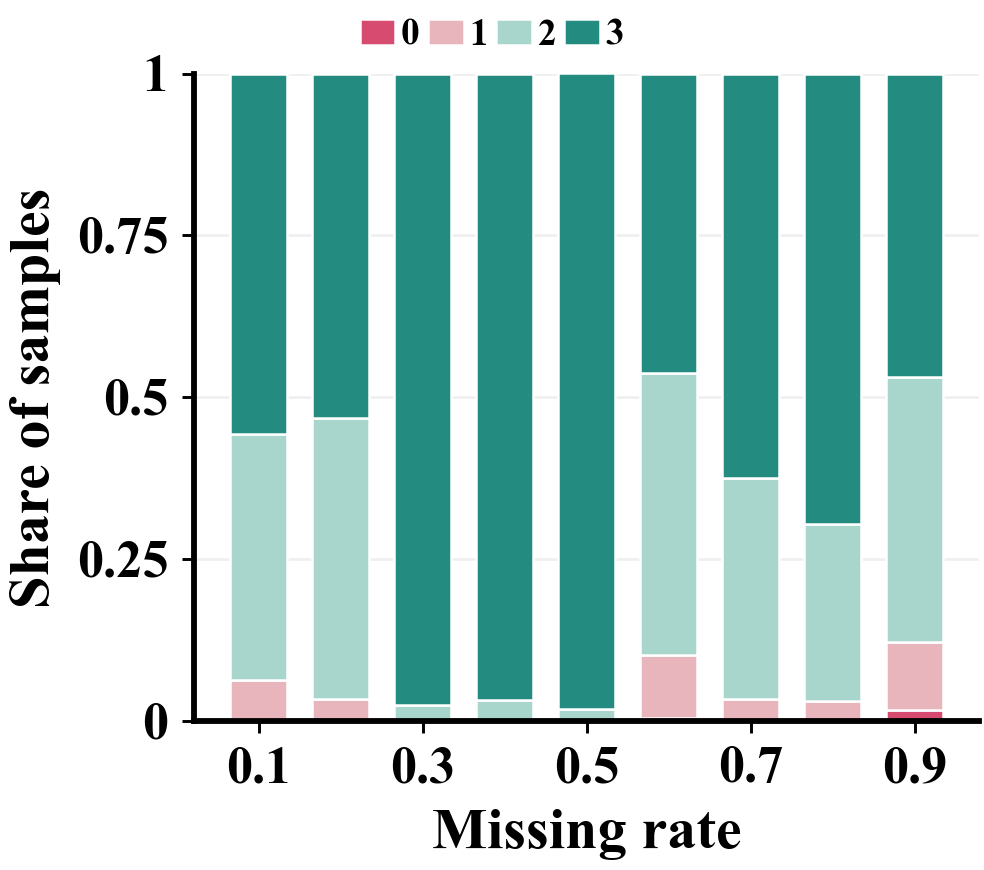}\caption{CMU-MOSI, $H^1\!\rightarrow\!H^2$}\end{subfigure}\hfill
\begin{subfigure}[b]{.243\textwidth}\centering\includegraphics[width=\linewidth]{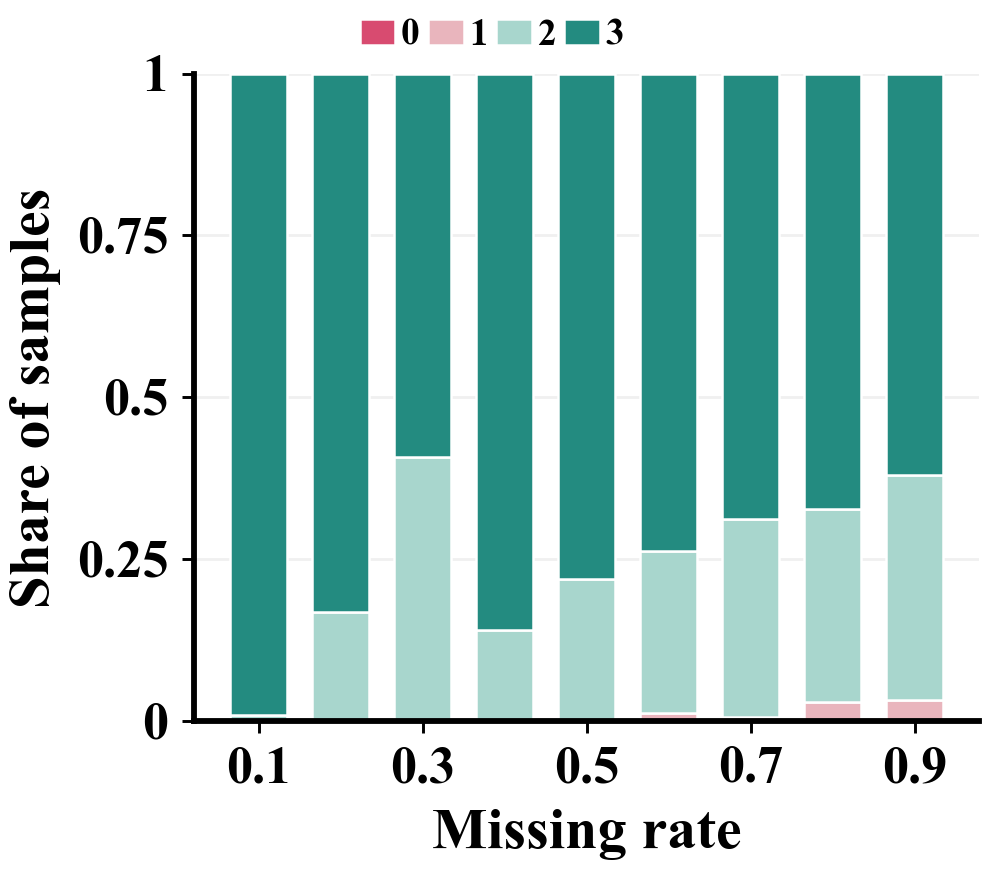}\caption{CH-SIMS, $H^1\!\rightarrow\!H^2$}\end{subfigure}\hfill
\begin{subfigure}[b]{.243\textwidth}\centering\includegraphics[width=\linewidth]{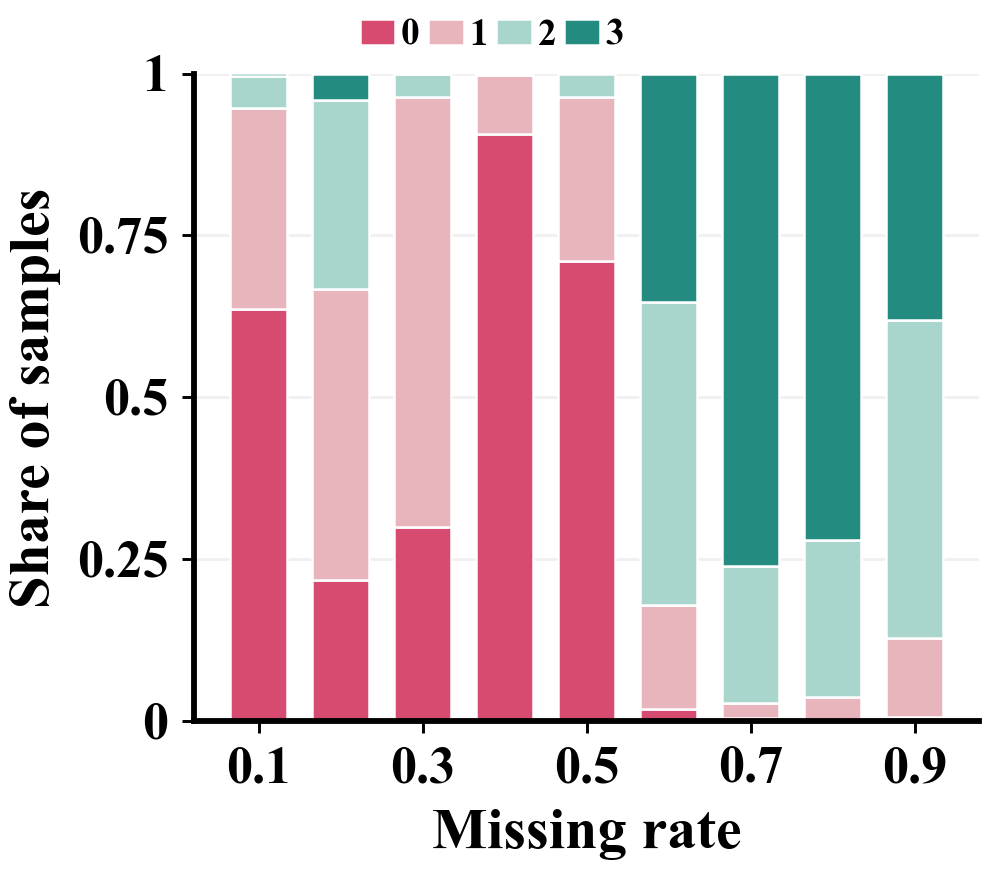}\caption{CMU-MOSI, $H^0\!\rightarrow\!H^3$}\end{subfigure}\hfill
\begin{subfigure}[b]{.243\textwidth}\centering\includegraphics[width=\linewidth]{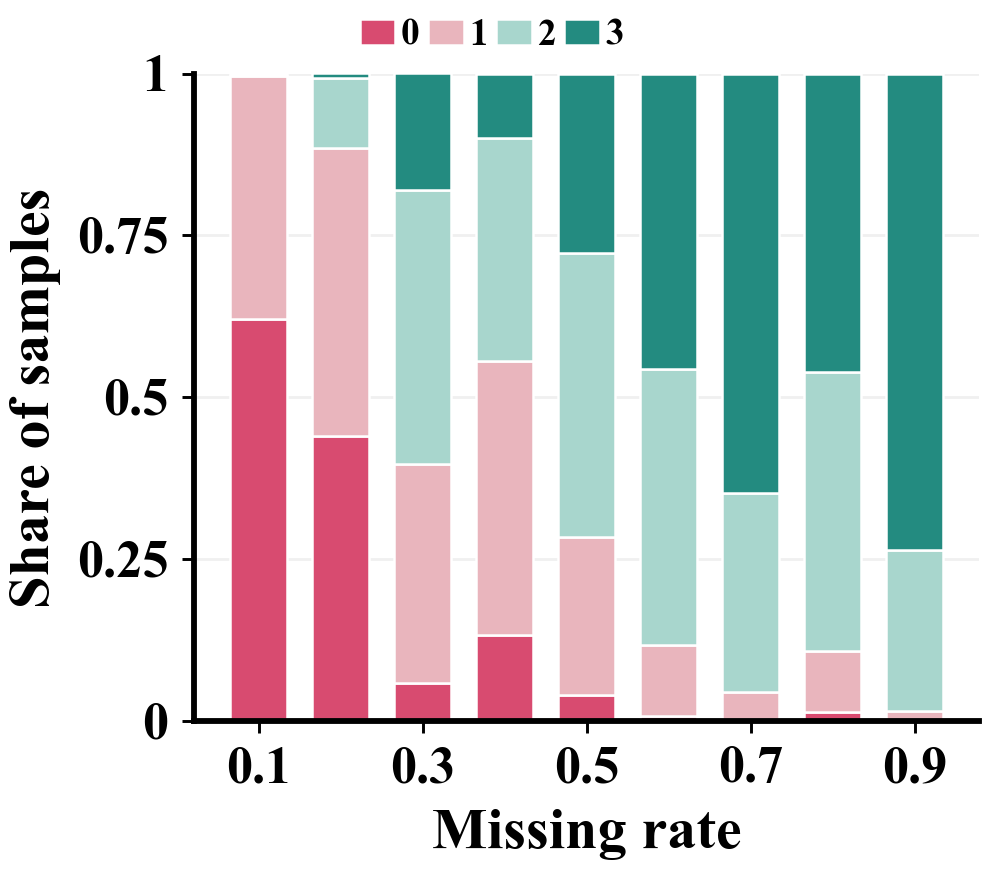}\caption{CH-SIMS, $H^0\!\rightarrow\!H^3$}\end{subfigure}
\caption{Joint content and context recovery across modalities. Each distribution shows the number of modalities exhibiting simultaneous reductions in content and context errors.}
\label{fig:joint_recovery}
\end{minipage}\par\medskip
Across utterance-rate pairs with both regions present in all modalities, 97.54\% exhibit joint improvement in at least two modalities from $H^1$ to $H^2$, and 73.69\% exhibit improvement in all three.

\section{Analysis of Content-Context Interactions}\label{app:interactions}
\subsection{Adaptive Context Integration}\label{app:gate}
Table~\ref{tab:gate_average} reports the average integration weights in Equation~\ref{eq:context_join} for original, preliminary, and content-conditioned context. The superscripts 2 and 3 denote the intra-modal and multimodal stages, respectively, and weights are averaged before and after content feedback.
Across the three modalities, the content-conditioned weight increases by 2.71--5.15 points, while the preliminary-context weight decreases by 2.96--4.91 points. The original-context weight changes by less than one point in each modality. Vision exhibits the largest increase in the content-conditioned weight, reaching 56.09\% in the multimodal stage. Audio retains the largest original-context weight of 41.41\%.

\par\medskip
\noindent\begin{minipage}{\linewidth}\centering\small\captionof{table}{Average source weights (\%) and change in the content-conditioned weight (percentage points).}\label{tab:gate_average}\begin{tabular*}{\linewidth}{@{\extracolsep{\fill}}lrrrrrrr@{}}\toprule
Modality & $w_o^2$ & $w_p^2$ & $w_c^2$ & $w_o^3$ & $w_p^3$ & $w_c^3$ & $\Delta w_c$ \\
\midrule
T & 34.36 & 22.44 & 43.20 & 34.61 & 19.48 & 45.91 & +2.71 \\
A & 40.65 & 17.03 & 42.32 & 41.41 & 12.35 & 46.24 & +3.92 \\
V & 31.34 & 17.72 & 50.94 & 31.10 & 12.81 & 56.09 & +5.15 \\
\bottomrule\end{tabular*}\end{minipage}\par\medskip

\subsection{Content-Induced Message Difference}\label{app:message9}
Following the message-difference ablation in Table~\ref{tab:architecture}, we compare the message difference with the joint attention message at 30\%, 60\%, and 90\% missingness across both datasets, three modalities, and two co-reconstruction applications. With model parameters fixed, we measure the relative reduction in context error before and after adaptive integration.

\par\medskip
\noindent\begin{minipage}{\linewidth}\centering\small\captionof{table}{Median reduction in context error (\%) from using the message difference.}\label{tab:local_message}\begin{tabular*}{\linewidth}{@{\extracolsep{\fill}}llrr@{}}\toprule
Modality & Stage & Before integration & After integration \\
\midrule
A & Intra & +14.70 & +2.51 \\
A & Multi & +13.57 & +2.72 \\
T & Intra & +3.13 & -0.32 \\
T & Multi & +2.88 & -0.34 \\
V & Intra & +14.58 & +5.98 \\
V & Multi & +15.98 & +8.81 \\
\bottomrule\end{tabular*}
\end{minipage}\par\medskip

\begin{figure*}[t]
    \centering
    \begin{subfigure}{0.245\textwidth}
        \centering
        \includegraphics[width=\linewidth]{fig_hyper_cmu_mosi_acc.png}
        \caption{CMU-MOSI: Acc-2}
    \end{subfigure}
    \hfill
    \begin{subfigure}{0.245\textwidth}
        \centering
        \includegraphics[width=\linewidth]{fig_hyper_cmu_mosi_f1.png}
        \caption{CMU-MOSI: F1}
    \end{subfigure}
    \hfill
    \begin{subfigure}{0.245\textwidth}
        \centering
        \includegraphics[width=\linewidth]{fig_hyper_ch_sims_acc.png}
        \caption{CH-SIMS: Acc-2}
    \end{subfigure}
    \hfill
    \begin{subfigure}{0.245\textwidth}
        \centering
        \includegraphics[width=\linewidth]{fig_hyper_ch_sims_f1.png}
        \caption{CH-SIMS: F1}
    \end{subfigure}
    \caption{Sensitivity of C3R to different loss weights on CMU-MOSI and CH-SIMS.}
    \label{fig:hyperparameter}
\end{figure*}

The modality-specific reductions in Table~\ref{tab:local_message} are more pronounced in acoustic and visual representations. After integration, the median reductions for vision increase from 5.98\% in the intra-modal stage to 8.81\% in the multimodal stage, while the corresponding acoustic reductions are 2.51\% and 2.72\%. Textual representations exhibit smaller reductions before integration and marginal increases in error afterwards. 

\section{Predictive Complementarity of Reconstructed Regions}
\label{app:predictive_value}
The lower panel of Table~\ref{tab:paths} examines the predictive complementarity of reconstructed content and context using a fixed trained model and prediction head. For each modality, the four prediction inputs are $[H^i]_M+[H^j]_R$ with $i,j\in\{0,3\}$. Let $F_{ij}^{\mathrm{region}}$ denote the average F1 across nine missing rates obtained using content from $H^i$ and context from $H^j$. The interaction $F_{33}^{\mathrm{region}}-F_{30}^{\mathrm{region}}-F_{03}^{\mathrm{region}}+F_{00}^{\mathrm{region}}$ is positive on both CMU-MOSI ($+0.77$ points) and CH-SIMS ($+1.46$ points). On CMU-MOSI, replacing context alone changes F1 by $-0.05$ points, whereas replacing it alongside reconstructed content yields 0.72 points. On CH-SIMS, the corresponding gains are 0.17 and 1.63 points. On both datasets, reconstructed context yields larger gains when paired with reconstructed content.

\section{Hyperparameter Sensitivity Analysis}
\label{app:hyperparameter}

We independently scale $\lambda_{\mathrm{clean}}$, $\lambda_{\mathrm{rec}}$, and $\lambda_{\mathrm{ctx}}$ by factors of $\{0.1, 0.5, 1, 2, 4\}$ relative to their default values at each missing rate, while keeping the other weights unchanged. Figure~\ref{fig:hyperparameter} presents the average Acc-2 and F1 across nine missing rates on CMU-MOSI and CH-SIMS. The default configuration achieves the highest performance on both datasets, with performance variations within 2.00 points across the examined weight scales. C3R consistently outperforms the strongest baselines on CMU-MOSI and maintains its performance advantage in nearly all configurations on CH-SIMS.

\end{document}